\documentclass[twocolumn,astrosymb,tighten,twocolappendix,longbib,trackchanges]{aastex7} 
\usepackage{mathrsfs}
\usepackage{subcaption}
\usepackage{nccmath,gensymb} 
\usepackage{xspace}
\usepackage{hyperref}


\newcommand{\pgopher}{\texttt{PGOPHER}\xspace}
\newcommand{\apDIBa}{15272~\r{A} DIB\xspace}
\newcommand{\apDIBb}{15672~\r{A} DIB\xspace}
\newcommand{\apDIBvala}{15272~\r{A}\xspace}
\newcommand{\apDIBvalb}{15672~\r{A}\xspace}
\newcommand\apMADGICS{\texttt{apMADGICS.jl}\xspace}

\newcommand{\refval}[1]{\textcolor{darkgray}{$\mathit{#1}$}}
\newcommand{\refrchi}[1]{{\small\textcolor{darkgray}{$\mathit{(#1)}$}}}

\newcommand{\Cfpsix}{C$_{60}^{+}$\xspace}

\shorttitle{Geometric Structure and Physical Parameters of DIB Carrier Molecules}
\shortauthors{Jespersen \& Saydjari}

\graphicspath{{./}{}}

\begin{document}

\title{The Geometric Structure and Physical Parameters of Two DIB Carrier Molecules:\\ A New Method using Rotational Temperature Variation}

\author[0000-0002-8896-6496, gname=Christian Kragh, sname=Jespersen]{Christian Kragh Jespersen$^{*}$}
\affiliation{David A. Dunlap Department of Astronomy \& Astrophysics, University of Toronto, Toronto, ON M5S 3H4, Canada}
\affiliation{Department of Statistical Sciences, University of Toronto, Toronto, ON M5S 3G3, Canada}
\affiliation{Department of Astrophysical Sciences, Princeton University, Princeton, NJ 08544 USA}
\affiliation{Canadian Institute for Theoretical Astrophysics, University of Toronto, Toronto, ON M5S 3H8, Canada}
\affiliation{Vector Institute, Toronto, ON M5G 0C6, Canada}
\affiliation{Data Sciences Institute, University of Toronto, Toronto, ON M5G 1Z5, Canada}
\email[show]{christian.jespersen@utoronto.ca}

\author[orcid=0000-0002-6561-9002,gname=Andrew,sname=Saydjari]{Andrew~K.~Saydjari$^{*,\dagger}$}
\affiliation{Department of Astrophysical Sciences, Princeton University, Princeton, NJ 08544 USA}
\affiliation{Department of Astronomy, New Mexico State University, Las Cruces, NM 88001 USA}
\email[show]{aksaydjari@gmail.com}

\correspondingauthor{Christian~Kragh~Jespersen \& Andrew~K.~Saydjari}

\begin{abstract}
While diffuse interstellar bands (DIBs) have been attributed to ro-vibronic transitions in molecules in the interstellar medium (ISM), the molecules giving rise to these transitions have been identified for only a few DIBs. However, DIBs are a powerful chemical handle that unveil large volumes of the Milky Way through modern, multi-object spectroscopic surveys. In this work, we leverage new measurements from large-scale spectroscopic surveys that reveal both the DIB profile and its derivative with respect to dust $R(V)$. We argue that the $R(V)$-derivative of the DIB lineshape can be interpreted as a rotational-temperature derivative for the DIBs we studied. We perform MCMC sampling of a forward model for the ro-vibronic lineshape using the molecular spectrum simulator \pgopher to obtain posteriors on physical molecular parameters. We present fits to two different DIBs, the \apDIBa and \apDIBb, finding $T_{\rm{rot}}=6.6^{+1.3}_{-1.1}$~K and $8.7^{+1.9}_{-1.6}$~K, respectively. Using the $R(V)$-derivative in addition to the usual DIB profile significantly tightens our posterior on molecule size and geometry, from which we infer that both molecules are prolate with axis ratios of $4.6^{+0.6}_{-0.5}$ ($7.1^{+1.2}_{-1.1}$) and $N_{\rm{carbons}} = 24.2^{+2.4}_{-2.0}$ ($20.3^{+1.6}_{-1.3}$). In addition, we provide the first measurement of $\mathrm{d}T_{\mathrm{rot}}/\mathrm{d}R(V)=2.7^{+0.8}_{-0.6}$~K ($2.8^{+0.8}_{-0.5}$~K). While we model the DIBs as ro-vibronic transitions, their implied pure rotational spectra are consistent with contributing to the anomalous microwave emission. Our geometric constraints are disjoint from theoretical and observational PAH catalogs, tentatively suggesting non-planar character for the \apDIBa, which we expect will help guide future theoretical and observational ISM molecular detection campaigns.
\end{abstract}


\section{Introduction}
\label{sec:intro}

\insert\footins{\footnotesize
$^{*}$ Equal Contribution.\par
$^{\dagger}$ NHFP Hubble Fellow.\par}
\setcounter{footnote}{0}

Diffuse interstellar bands (DIBs) represent one of the oldest open problems in astrophysics. First reported over a century ago as anomalous absorption features in the spectra of reddened stars \citep{Heger1922}, well over 500 DIBs are now cataloged, spanning from the optical to the near-infrared \citep[NIR;][]{Fan2019}. Their equivalent widths scale broadly with dust column density, establishing them as valuable interstellar absorption features \citep{Merrill1934, Herbig1995}. Yet despite decades of dedicated laboratory and observational effort, the carrier molecules responsible for the vast majority of DIBs remain unidentified.
 
The balance of evidence strongly favors gas-phase organic molecules as DIB carriers, most plausibly polycyclic aromatic hydrocarbons \citep[PAHs;][]{LegerDHendecourt1985, vanderZwetAllamandola1985, Crawford1985, Salama1996, Tielens2008} or related carbonaceous species such as fullerenes, carbon chains, or their ions \citep[see][for reviews]{Herbig1995, Snow2006, Linnartz2020}. The most direct evidence for a molecular origin comes from the substructure visible at high spectroscopic resolution in a handful of DIBs: the P, Q, and R branches\footnote{Corresponding to transitions with rotational quantum number changes of $\Delta J = -1, 0, 1$.} characteristic of rotational transitions in heavy polyatomic rotors \citep{Sarre1995, Kerr1996, Kerr1998}. The rotational transitions often occur in combinations of rotational and vibrational transitions, called \textit{ro-vibrational}, as well as combined rotational, vibrational, and electronic transitions, called \textit{ro-vibronic} \citep{Bernath2020_book}.\footnote{More formally, a ro-vibronic transition is an electronic transition between two electronic states that is accompanied by simultaneous changes in both the vibrational ($v$) and rotational ($J$) quantum numbers.} Modeling these rotational envelopes constrains the moments of inertia of the carriers, pointing to species with tens of carbon atoms \citep{EhrenfreundFoing1996, Cami2004_DIB_rot_temp, MacIsaac2022_EDIBLESV_rottemp_and_constants, Ebenbichler2022_CRIRES}. To date, the only DIB carrier to be confidently identified by laboratory gas-phase spectroscopy is the buckminsterfullerene cation \Cfpsix, responsible for 4--5 NIR DIBs \citep{Foing_1994_Natur, Campbell_2015_Nature_C60plus_DIB, lykhin2018electronic, Cordiner_2019_C60_HST}.

The scarcity of identifications reflects the sparseness of the observables. Each carrier presents at most a few broad bands in which the underlying rotational structure is blended into a smooth envelope at most accessible spectral resolutions. To secure a match requires gas-phase laboratory spectra of cold, large, and often unstable candidate molecules --- a major undertaking even for a single species such as \Cfpsix\ \citep{Campbell_2015_Nature_C60plus_DIB}. Theoretical predictions of vibronic transition wavelengths are also not yet accurate enough to substitute for laboratory confirmation \citep{DouglasWalker2025_labC60_C70}. The contrast with radio identification is striking. There, a single species may produce tens to hundreds of narrow, pure rotational lines whose frequencies can be matched to laboratory rest frequencies to within the linewidth, enabling unambiguous identifications. This success includes the first detections of specific PAHs in the ISM: indene, the cyanonaphthalenes, the cyanopyrenes, and others \citep{McGuire2021, Burkhardt2021, Sita2022, Wenzel2024Sci, Cernicharo2024, Cabezas2025AA, Wenzel2025NatAs}. However, these detections rely on deep integrations toward mostly cold, dense, quiescent gas, to date essentially all toward a few noteworthy molecular clouds such as TMC-1 and Sgr B2 \citep{McGuire_2022_review}. These limitations further disfavor radio detections for larger molecules or in the diffuse and translucent ISM, where DIB carriers are mostly thought to reside. DIBs are thus the most direct spectroscopic handle available on large molecules in the diffuse ISM, and, through modern surveys, one that is measurable over enormous Galactic volumes \citep{Lan_2015_DIB_correlations_SDSS, Saydjari2022, Schultheis_2023_Gaia_DIB_catalog}.

In the absence of line-by-line identifications, the most informative observable has so far been the DIB lineshape (or profile) itself. Dedicated surveys, most prominently EDIBLES \citep{Cox2017_EDIBLES_survey}, have pushed this approach furthest in the optical: sightline-to-sightline variations of DIB profiles have been used to constrain carrier sizes \citep[][who model a single rotational constant]{MacIsaac2022_EDIBLESV_rottemp_and_constants} and to tie profile shape changes to changes in the carrier's rotational temperature \citep{Bhatt2025_EDIBLES_6614_CHplus}. Comparisons of profile variations across DIBs have likewise been used to sort them into families that may share common carriers or formation mechanisms \citep{Ebenbichler2022_CRIRES, Ebenbichler_2024_EDIBLES_DIB_correlations}. In the NIR, \citet{Geballe2011} discovered a family of $H$-band DIBs toward the Galactic Center, of which the two strongest, at 15272\,\AA\ and 15672\,\AA, were subsequently characterized over sightlines covering a large fraction of the sky with APOGEE \citep{Zasowski2015_APOGEE, Elyajouri2017}. At APOGEE's $R\sim22{,}500$ the envelope is resolved but its substructure is not.\footnote{Even at $R\approx600{,}000$ \citep{Sarre1995}, many DIB profiles appear only as smooth rotational envelopes.} Instead, the power of combining $\sim10^5$ detections and careful correlations with extinction curve structure enables exquisite S/N and precise profile variation measurements \citep{Saydjari2022, SaydjariGreen2026_DIBs_ApJ} that push DIB profile studies into a new statistical regime.

\subsection*{The profile-fitting challenge: fundamental degeneracies}

Two degeneracies limit what a single DIB profile can reveal about its carrier. First, the shape of the rotational envelope is set jointly by the rotational constants, $A$, $B$, and $C$, each inversely proportional to the moments of inertia with respect to different axes, and the rotational excitation temperature $T_{\rm{rot}}$: a colder, larger molecule produces an envelope similar to that of a warmer, smaller one \citep[see e.g., Equation 1 of][]{MacIsaac2022_EDIBLESV_rottemp_and_constants}. Second, a single profile cannot constrain the full three-dimensional geometry of an arbitrary molecule, defined by three potentially unequal rotational constants. As we will show in \S\,\ref{sec:compare_dT}, only a single rotational constant is meaningfully constrained when only the DIB lineshape is used. Thus, a single dominant rotational constant, $B$, has typically been inferred when fitting only the profile of a DIB. Assumptions about the molecular geometry must stand in for the missing information, and the results are correspondingly sensitive to them: \citet{MacIsaac2022_EDIBLESV_rottemp_and_constants} show that these assumptions greatly impact derived rotational constants and molecular sizes.
 
Under some conditions, the first of these degeneracies have been broken. \citet{Cami2004_DIB_rot_temp} pioneered the extraction of physical parameters from profile fits, deriving rotational temperatures and a single rotational constant for the $\lambda6614$ carrier. They used variations in the separations of its P, Q, and R branch peaks, using mixtures of Gaussians fitted to many different sightlines with ultra-high resolution spectra, under the assumption that the linear- and spherical-top cases remain good approximations for the true carrier molecule. Where a temperature cannot be measured this way, others have sometimes assumed it. \citet{Huang2015_5797_carrier_size} fix their temperature to the CN excitation temperature to constrain the size of the $\lambda5797.1$ carrier, \citet{EhrenfreundFoing1996} adopt UV-measured gas kinetic temperatures, and \citet{MacIsaac2022_EDIBLESV_rottemp_and_constants} transfer the rotational temperature measured for one DIB to constrain the rotational constants of others. Conversely, one may also assume the rotational constants of known molecules and fit for the temperature. All of these approaches to direct profile fitting clearly have significant drawbacks and often rely on strong and likely false assumptions. Simultaneous determination of the full molecular geometry and $T_{\rm{rot}}$ directly from the DIB therefore requires a second observable.

\subsection*{A new observable: the $R(V)$-derivative}

Variation in the extinction curve of interstellar dust is often parameterized by a single scalar, $R(V) \equiv A_V/E(B-V)$. Historically, decreases in dust $R(V)$ have been attributed to decreases in the average dust grain size \citep{Draine2011_book}. However, recent work has suggested that decreases in dust $R(V)$ may also be driven by an increase in the population of PAHs in the ISM \citep{Zhang_RVPAH_2025}. In either case, dust $R(V)$ is a tracer for changes in the ISM environment.

\citet{SaydjariGreen2026_DIBs_ApJ} combined a catalog of DIB measurements from SDSS DR17/APOGEE spectra with a catalog of $R(V)$ measurements from GaiaXP in order to measure not only the mean DIB profile $\partial f(\lambda)/\partial E$ (the profile per unit extinction), but also for the first time its derivative with respect to the dust extinction curve $R(V)$ parameter, $\partial f(\lambda)/\partial R(V)$. This second observable\footnote{Which we term the DIB $R(V)$-derivative and was termed the $R(V)$-\emph{response function} by \citet{SaydjariGreen2026_DIBs_ApJ}.} captures how the DIB absorption lineshape changes as a function of dust environment across the Galaxy. 

Inspection of the DIB $R(V)$-derivative for two DIBs in APOGEE shown in Figures \ref{fig:AB_chemistry_15272} and \ref{fig:AB_chemistry_15672} reveals that the single peak of the DIB profile with respect to extinction appears to split into two peaks bracketing the original central wavelength. This morphology is qualitatively consistent with an increase in rotational temperature, which shifts the approximately Boltzmann distribution of rotational levels to higher energies, increasing the strength of rotational transitions further in the tails (both P and R branch) of the rotational envelope centered on the DIB. In addition, recent work performing radiative transfer of O and B stars from Gaia through 3D dust maps has shown that an increase in $R(V)$ is correlated with an increase in the interstellar radiation field (ISRF) strength \citep{Bish_2026_arXiv,Lomeli_2026_arXiv}. This independent measurement provides a plausible mechanism, the increased ISRF strength, for how an increase in dust $R(V)$ is connected to an increase in the rotational temperature of diffuse interstellar bands, see \S\,\ref{subsec:isrf}.

This motivates modeling $\partial f(\lambda)/\partial R(V)$ as a combination of the DIB profile itself (reflecting a change in carrier column density with environment) and the \emph{temperature derivative} of the DIB profile, $\partial p(\lambda)/\partial T$ (reflecting the change in rotational level populations with the carrier's excitation temperature). As we will show, this interpretation leads to an excellent fit to the data. Because the dependence of $\partial p (\lambda)/\partial T$ on $T_{\rm{rot}}$ and the rotational constants is distinct from that of the DIB profile $p$, fitting these two observables together effectively breaks much of the degeneracy described above.

We considered several alternative hypotheses for the substructure in the $R(V)$-derivative. Changes in the width of the instrumental LSF can produce a double peaked structure, but cannot reproduce the asymmetric peak depths or fit both the shape of the core and wings of the $R(V)$-derivative. We also ruled out substantial correlations or bimodalities in the distribution of observed DIB velocities with $R(V)$. The double-peaked-asymmetric structure was also present when cutting out hot ($T_{\rm eff}>7000$~K) stars, restricting to either low or high surface gravity stars ($\log(g)\geq2.2$ or $\log(g)<2.2$) or restricting metallicity to either $[X/H]<-0.2$ or $[X/H]>-0.2$, suggesting the substructure does not result from a variation in the quality of the MADGICS components modeling of different stellar types. 

\subsection*{This work}

In this paper we use the DIB profiles and $R(V)$-response functions measured by \citet{SaydjariGreen2026_DIBs_ApJ} for the \apDIBa and \apDIBb to place simultaneous Bayesian constraints on the rotational constants, rotational temperature, ro-vibronic coupling parameters, Lorentzian broadening, dipole moment ratios, as well as the change in rotational temperature and DIB strength with $R(V)$. We compute ro-vibronic lineshapes and their temperature derivatives with \pgopher \citep{Western2017_pgopher} for asymmetric tops with $C_s$ symmetry, and sample the posterior over all model parameters with the affine-invariant ensemble sampler \texttt{emcee} \citep{emcee}. The combination of modeling DIB profiles and temperature-responses yields posteriors that are, for the first time, simultaneously informative about \emph{(i)} all three principal rotational constants ($A$, $B$, $C$), and thereby the carriers' sizes and geometries; \emph{(ii)} the rotational excitation temperature $T_{\rm{rot}}$; \emph{(iii)} the rate of change of DIB strength and temperature with $R(V)$; and \emph{(iv)} ro-vibronic coupling constants, which constrain excited-state geometry changes. We also evaluate the pure rotational spectra implied by our posteriors and show they are consistent with the spectral shape of the Anomalous Microwave Emission (AME).
 
The remainder of this paper is structured as follows. \S\,\ref{sec:data} describes the observed DIB profiles and $R(V)$-response functions. \S\,\ref{sec:modmeth} presents our forward model and sampling setup. \S\,\ref{sec:results} presents the derived properties and parameters, with thermal properties in \S\,\ref{subsec:thermprop} and molecular properties in \S\,\ref{subsec:molprop}. \S\,\ref{sec:discussion} further contextualizes our results, as we quantify the impact of the $R(V)$-derivative on the inference in \S\,\ref{sec:compare_dT}, derive the implied dependence of rotational temperature on the interstellar radiation field strength in \S\,\ref{subsec:isrf}, and connect our carriers to the AME in \S\,\ref{subsec:AME}. We summarize our conclusions in \S\,\ref{sec:conc}.

\section{Data} \label{sec:data}

The DIB profiles and $R(V)$ derivatives in our work closely follow the procedure described in \citet{SaydjariGreen2026_DIBs_ApJ}, use publicly available data released in that work, and add an additional jackknifing step to generate more robust error bars. This jackknifing was conservative, which appears to be borne out in the reduced-$\chi^2$ values we find below. We summarize the key steps here, but direct readers to \citet{SaydjariGreen2026_DIBs_ApJ} and the code/data release in \S\,\ref{sec:dataavail} for more details.

Broadly, we combine measurements of the spectral residuals from a Bayesian component separation pipeline (\apMADGICS\footnote{\url{https://github.com/andrew-saydjari/apMADGICS.jl}}) applied to APOGEE spectra \citep{Saydjari_APOGEE_DIB_unpub} from SDSS DR17 \citep{sdss_dr17_2022} with a dust extinction curve catalog derived from GaiaXP spectra \citep{Green_2025_ApJ}. In the crossmatch between these two samples, we find 40,303 APOGEE spectra. The number of crossmatches is mainly restricted because GaiaXP is magnitude-limited to within 2 kpc and APOGEE focused on more distant, highly-reddened giants. 

The \apMADGICS pipeline uses Marginalized Analytic Data-space Gaussian Inference for Component Separation (MADGICS) to simultaneously model and marginalize over uncertainties in the contributions from the Earth's atmosphere, the spectrum of the targeted star, and DIBs from the ISM. A major benefit of this approach is that it significantly reduces biases in measurements of the lower S/N DIB profiles compared to the relatively higher S/N stellar absorption lines and sky absorption/emission lines. In addition, because \citet{Saydjari_APOGEE_DIB_unpub} explicitly measured the DIB velocities, we can inspect the APOGEE spectral residuals (after modeling the star and Earth's atmosphere) in the rest frame of the DIBs. This allows us to better differentiate structure in our residuals that is associated with the DIB lineshape as opposed to stellar or atmospheric residuals.

The dust extinction curve catalog from \citet{Green_2025_ApJ} parametrizes dust extinction with an extensive extinction parameter $E$ and 12 additional data-driven intrinsic parameters controlling variation of the dust extinction curve ($x_1$, ..., $x_{12}$). After converting extinction $E$ to an equivalent H-band attenuation $A_{H}$, we perform a per-wavelength-bin linear fit of the continuum-normalized spectral residuals from APOGEE in the \apDIBa rest-frame with $A_{H}$ and the three most important of the intrinsic extinction curve parameters as $A_{H}x_1$, $A_{H}x_2$, and $A_{H}x_3$. However, in this work we only consider the resulting linear coefficients as a function of wavelength (the ``response functions'') for $A_{H}$ and $A_{H}x_1$. As shown in Figure 3 of \citet{SaydjariGreen2026_DIBs_ApJ}, for a vast majority of the sight lines in our sample, $x_1$ is well-approximated as being linearly related to $R(V)$, where $R(V) \approx 3.21 + 0.30 \, \times x_1$.

We repeated the linear fit described above, excluding groups of approximately 1000 samples of DIB spectra at a time. These groups of 1000 DIB spectra were selected to contain all spectra obtained with a given ``plate'' (physical configuration of fibers on the telescope) and grouped observations with contiguous plate numbers together. Our goal with this procedure is to identify variations in the spectral response functions that are the result of transient systematic effects that may have impacted only a few observations (e.g. weather). We then use standard jackknifing procedures to provide an improved estimate of the mean and covariance of the spectral response functions, the final DIB profiles and $R(V)$-derivatives used in this work. Thus, the data shown in Figures \ref{fig:AB_chemistry_15272} and \ref{fig:AB_chemistry_15672} are average linear response profiles across the whole sample. We never show DIBs from specific sightlines. Our data have median $A_V$ of 1.4 (1st-99th percentile: 0.5-3.0), and median $R(V)$ of 2.1 (1st-99th percentile: 2.7-3.7).

\section{Model and Methods} \label{sec:modmeth}

We now build a single model to explain two coupled observables: the rotationally-broadened lineshape of the DIB carrier, $\partial f/\partial E$ (where $f=1-\frac{F_\mathrm{observed}}{F_\mathrm{continuum}}$), and its response to variation in the line-of-sight (LOS) extinction curve, $\partial f/\partial R(V)$. The DIB lineshape itself is modeled as the envelope formed by the dense, unresolved manifold of rotational transitions on top of the carrier's vibronic transition.\footnote{The energy difference in the vibronic transition sets the central wavelength of the rotational bands.} Its $R(V)$-derivative captures how that envelope changes with environment: this change may include both the overall column density and the rotational temperature of the carrier.

Both observables are generated by a single forward model, with their shapes primarily set by two ingredients. The first is the spacing and thermal population of the rotational levels, governed by the rotational constants $(A, B, C)$ and the rotational excitation temperature $T_\mathrm{rot}$. The second is the set of selection rules that determine which transitions are allowed, governed by the orientation of the (transient or static) dipole moment. These selection rules are dictated by the molecular symmetry group. The symmetry of the carrier dictates how many non-zero dipole moments may excite rotational transitions.

Since the carrier is unknown, we cannot fix its symmetry \textit{a priori}. We instead treat the symmetry assumption as a modeling choice, heuristically progressing from very simple symmetries to progressively more complex groups until we arrive at a symmetry group capable of expressing our data, without being unnecessarily complicated.\footnote{Following an Occam's Razor or ``Everything should be as simple as possible, but no simpler'' approach.} We finally adopt the asymmetric-top $C_s$-symmetry, introduced fully below. For simplicity and clarity, we present only results with $C_s$-symmetry in the main text, relegating alternative symmetry point groups ($C_{2v}$ and linear) to the Appendix, where we furthermore demonstrate that our conclusions are robust to a small perturbation in the point group symmetry.

\subsection{Model with $C_s$ - Symmetry for Asymmetric Tops} \label{sec:modelCs}

After tests of several more restrictive symmetry groups, we adopt an asymmetric top with $C_s$ - symmetry as the least complex model and symmetry group still able to satisfactorily model our data. The $C_s$ point group is of fairly low symmetry, containing only one mirror plane symmetry (in addition to the identity operation). In a $C_s$ molecule, there are two possible axes with a nonzero dipole moment. As an example, molecules resembling graphitic sheets, possibly including in-plane functional groups (e.g., an aldehyde) satisfy this symmetry group. These kinds of molecules are thought to be prevalent in the ISM, with their C-H (ro)vibronic transitions giving rise to the well-known PAH (polycyclic aromatic hydrocarbon) emission features in the infrared \citep{Sandford_2013_PAH_CH}. 

We now turn to the physical motivation for the model we fit to our data. One equation is necessary to describe the directly measured DIB profile. This equation must be coupled to a second, describing the $R(V)$-derivative of the DIB. As discussed above, changes in $R(V)$ capture changes in the ISM environment, which may alter both the abundance and the thermal conditions of the carrier. We therefore model the response of the DIB to $R(V)$ as a linear combination of two effects: a change in the overall strength of the band, and a change in its profile arising from a change in the carrier's rotational temperature.
To fit the model spectra and their temperature derivatives to the observed response functions, we thus adopt the following model

\begin{ceqn}
\begin{align} \label{eq:modelCs}
 \frac{\partial f}{\partial E} &= d + \gamma \left( p_1 + r p_2 \right) \\\nonumber
 \frac{\partial f}{\partial R(V)} &= e + \alpha \left( p_1 + r p_2 \right) + \beta \left( \frac{\partial p_1}{\partial T} + r \frac{\partial p_2}{\partial T} \right)
\end{align}
\end{ceqn}

\noindent where $d$ and $e$ are constants to account for variations in the zero point of the spectral residuals. The $p_1$ and $p_2$ are the dimensionless rotational spectral profiles for the two different dipole moments allowed by the $C_s$ group, both convolved with the instrumental LSF ($R\sim 22,500$), and a Lorentzian broadening component, the physical interpretation of which will be discussed in \S\,\ref{subsec:lorentz}. $\alpha$, $\beta$, and $\gamma$ are simply constants of proportionality describing how the simulated rotational spectral profiles $p$ and their temperature derivatives contribute to the observed response functions. All of these constants of proportionality can be linearly optimized. Due to the combination of spectra for the different dipole moments, we must also fit for one additional constant: the ratio of the (square) of the transition moments along the two axes. This new constant, $r$, unfortunately introduces a nonlinearity into the fit which we must handle by gradient-based non-linear optimization in the one nonlinear dimension with linear optimization at each step for the rest of the coefficients. However, this step adds little computational complexity relative to the ro-vibrational spectrum synthesis.

In Equation \ref{eq:modelCs}, we do not explicitly show the dependence of the $p_i$ on broadening, molecular, and environmental parameters: three rotational constants ($A$, $B$, $C$), rotation-vibrational coupling constants ($\alpha_{A}$, $\alpha_{B}$, $\alpha_{C}$), Lorentzian broadening $\tau$, and rotational excitation temperature $T_\mathrm{rot}$. These parameters will be described in more detail in \S \ref{sec:PGOPHER}.

While we could consider a fully general case of a molecule with $C_1$ symmetry and possibly nonzero dipole moments for all three axes, doing so would add a third band-type component that the data give us no reason to add. The $C_s$ model presented here already reproduces all the main features of both the direct profiles and the $R(V)$-derivative for both DIBs investigated here. Meaningfully constraining a $C_1$ model\footnote{$C_1$ is also somewhat physically disfavored, as most planar aromatic carriers theorized to be responsible for DIBs would have a negligible out-of-plane transition moment, leaving precisely the two axes that $C_s$ already accommodates.} would require either substantially more data or considerably tighter error bars on the response functions, which we hope to obtain in future work, aided by ongoing improvements to the APOGEE pipeline. We therefore adopt $C_s$ as our fiducial model: no more complex than the data demand, and no less.

\subsection{\pgopher and our forward model} \label{sec:PGOPHER}

We now turn our attention to simulating ro-vibrational spectra. \pgopher \citep{Western2017_pgopher} is a comprehensive spectral simulation package capable of modeling a wide variety of rotational, vibrational, and electronic transitions across an extensive range of molecular symmetries and physical conditions. We employ a targeted subset of this functionality: the ro-vibronic asymmetric top simulator, which, given a set of molecular and thermal parameters, calculates a full set of energy levels and intensities of transitions between those levels in order to synthesize a theoretical spectral profile $p(\lambda)$. Concretely, for a molecule with rotational constants $(A, B, C)$, ro-vibrational coupling constants $(\alpha_A, \alpha_B, \alpha_C)$, rotational excitation temperature $T_\mathrm{rot}$, and central wavelength shift $\Delta\lambda_\mathrm{cen}$, \pgopher evaluates the full sum over allowed rotational transitions with H\"{o}nl-London-weighted intensities and Boltzmann-weighted level populations for each of the two transition-dipole aces. The ro-vibronic coupling constant parameterization we used defines $\alpha_X \equiv (1 -\frac{X_{\rm{upper}}}{X_{\rm{lower}}})$ to encode approximately the extent to which the molecule may stretch (giving $\alpha_X>0$) or contract (giving $\alpha_X<0$) when in the excited state. For linear molecules, $\alpha_X$ is generally positive, but for larger molecules like PAHs, this is not guaranteed, which is why we allow the ro-vibronic couplings to take on both signs.\footnote{See Table \ref{tab:roviblit} for a compilation of literature ro-vibronic coupling constants of selected molecules similar to those studied here.} For ease of interpretation, we will report all $\alpha_X$ as percentages. 

The resulting infinite resolution (stick) spectrum from the quantum calculation in \pgopher is broadened in two stages. First, a Lorentzian profile of adjustable width ($\tau$) accounts for any possible finite excited-state lifetime of the carrier (homogeneous line broadening) or superposition of different Gaussian velocity dispersions of the carrier molecules along different sightlines.\footnote{This tends to give a Student's t-distribution which closely resembles a Lorentzian.} The question of which of these is the main contributor to the Lorentzian will be discussed in \S \ref{subsec:lorentz}. Second, the broadened spectrum is convolved with the instrumental line-spread function (LSF), which we take as the average LSF across the two APOGEE spectrographs: the instrument mounted on the 2.5\,m SDSS Telescope at Apache Point Observatory (APO), New Mexico, and that on the 2.5\,m Ir\'{e}n\'{e}e du Pont Telescope at Las Campanas Observatory (LCO), Atacama, Chile. The LSF has a typical resolving power of $R \sim 22{,}500$.

For both DIBs, the ground-to-excited-state transition energy is initialized to match an approximately known central wavelength of each band, so that the simulator is anchored to the observed DIB position. However, in order to explore asymmetric line profiles that can change the apparent central wavelength of the transition, we add freedom for the model to fit a small wavelength offset $\Delta\lambda_\mathrm{cen}$. This is especially important for the \apDIBb whose rotational envelope produces a strongly tilted, non-Gaussian contour. The theoretical temperature derivative $\partial p(\lambda)/\partial T$ required by Equation~\ref{eq:modelCs} is obtained by finite difference, synthesizing two spectra at $T$ and $T + \Delta T$. We use $\Delta T = 0.05\,\mathrm{K}$, though we find our results are insensitive to this choice.

\subsection{Sampling and Priors} \label{sec:MCMC}

We sample the posterior distributions of all molecular parameters using the affine-invariant ensemble sampler \texttt{emcee} \citep{emcee}. For a given proposed parameter vector $\boldsymbol{\theta} = (T_\mathrm{rot}, A, B, C, \alpha_A, \alpha_B, \alpha_C, \tau, \Delta\lambda_\mathrm{cen})$ input to \pgopher, the log-posterior is the sum of the log-prior $\ln \pi(\boldsymbol{\theta})$ and the log-likelihood $\ln \mathcal{L}(\boldsymbol{\theta})$, where the latter is computed by calling \pgopher to generate the forward model spectra as described in \S\,\ref{sec:PGOPHER}. 

We adopt a Gaussian Likelihood Function, using only the diagonal of the covariance matrix, although future work should easily be able to include full covariances since these are included in the public data release of \cite{SaydjariGreen2026_DIBs_ApJ}.

Our prior on temperature follows a log-normal distribution centered at $T = 25$\,K with width $\sigma = 0.4$\,dex, reflecting the typical range of excitation temperatures in diffuse interstellar clouds \citep{Kazmierczak2009_DIB_cloud_molecule_temperature}. The prior is truncated at 3 and 100 K, with the lower bound reflecting the CMB temperature. The ro-vibrational coupling constants $\alpha_X = \left( 1 - \frac{X_{\mathrm{upper}}}{X_{\mathrm{lower}}}\right)$ are assigned Gaussian priors centered at zero with width $\sigma_\alpha$ (default $10\%$), penalizing large changes in geometry as the molecule goes to higher vibrational states, as these large changes are rare in the kinds of molecules thought to be responsible for DIBs (see e.g., Table \ref{tab:roviblit}). The Lorentzian width, $\tau$, is assigned an exponential prior with slope $\tau_0$ (default $0.15$\,cm$^{-1}$), encoding our expectation of small intrinsic widths unless strong evidence to the contrary is present. Our central wavelength offset prior is a Gaussian with width 0.01 $\mathrm{Å}$ for the \apDIBa, and 0.1 $\mathrm{Å}$ for the \apDIBb, since the asymmetric profile required to fit the \apDIBb can cause strong central offsets as the rotational and ro-vibrational constants are varied. For the ease of obtaining some familiarity with how the offset varies as the rotational and ro-vibrational coupling constants vary, we refer the reader to \href{https://astrockragh.github.io/project/molecule_simulator/}{this online tool} which we have built for easy access to representative DIB profiles simulated with \pgopher. 

We adopt flat priors for all rotational constants spanning $15-9000\,\mathrm{MHz}$, and we further enforce the hierarchy $A \geq B \geq C$ in order to avoid computational degeneracies.\footnote{In $C_{2v}$, the typical \pgopher implementation is $C \geq B \geq A$, but in the text, we always use $A \geq B \geq C$.} We also choose to impose a prior on the \textbf{inertial defect}, $\Delta \equiv I_C - I_B - I_A \propto \frac{1}{C} -\frac{1}{B} - \frac{1}{A}$. The static equilibrium geometry of molecules must have $\Delta\leq0$, $\Delta = 0$ in the case of a fully planar molecule (by the perpendicular axis theorem). $\Delta>0$ can occur through quantum zero-point out-of-plane fluctuations, but these tend to be small relative to $I_C$. If we consider known interstellar PAHs, we see that $\Delta/I_C$ is at most on the order of $+0.1\%$ \citep{AliHaimoud2014}, and more often negative, as can be seen in Table \ref{tab:radioPAHs}. Inspired by this, we impose a prior on $\Delta/I_C$ which is flat for all $\Delta/I_C \leq 0$ and falls off above this in a Gaussian manner with $\sigma = 5 \%$, 50 times the maximum of normal ISM PAHs. We discuss this prior in depth in Appendix \ref{appsec:inertial_defect_prior}.

Given a set of \pgopher-synthesized profiles, the constants of proportionality in Equation \ref{eq:modelCs} are not sampled directly by \texttt{emcee}. The one nonlinear scalar --- the transition-dipole axis ratio $r$ --- is optimized at each likelihood evaluation by a one-dimensional L-BFGS-B minimization over the combined $\chi^2$ of both the profile and the $R(V)$-response fits. All remaining linear coefficients $(\gamma, \alpha, \beta, d, e)$ are solved for analytically at each value of $r$ using weighted linear least squares. 

Each call to \pgopher constitutes the dominant computational cost of the pipeline, requiring $\sim$1--5\,s per spectrum evaluation. Smaller values of rotational constants and higher temperatures require simulating more levels, increasing computational costs.\footnote{In contrast, more restrictive symmetries speed up the calculations.} Given that convergence of the posterior in this high-dimensional parameter space demands $\gtrsim\!10{,}000$ sampler steps across 92 walkers, the total number of forward model evaluations is substantial; we therefore distribute the \texttt{emcee} walkers across many parallelized CPU cores, with all other likelihood operations --- coefficient solving, residual computation, and log-probability evaluation --- adding negligible overhead by comparison. The \texttt{emcee} parallelization is however quite inefficient, adding significant overhead. In total $\approx\,$5,000 CPU hours are required per $C_{s}$ fit, reflecting the complexity and sophistication of the forward model.\footnote{For $C_{2v}$ fits, $\approx\,$2,500 CPU hours are required.} To better guide the chains to converge to a global minimum, we run the first half of our steps with an emphasis on the center of the $R(V)$-derivative profile by halving all uncertainties within 10 bins of the center of the $R(V)$-derivative. Without this emphasis, the chains often get stuck in a ``smooth'' but slightly inferior solution without fully capturing the features in the $R(V)$-derivative. The final half of the chain considers only the original uncertainties to obtain an honest posterior.

We test the convergence of our chains by a series of statistics.

\begin{itemize}
    \item Chains must contain enough samples: We require the chain length to be at least 30 times longer than the integrated autocorrelation times\footnote{Time here refers to a number of MCMC steps.} for all parameters \citep{emcee}.
    \item Chains must be stable: The autocorrelation time cannot change significantly ($\gtrsim5\%$) over the last autocorrelation time.
    \item Efficient exploration of the posterior: The acceptance fraction must be above 0.15, and ideally above 0.2 \citep{Roberts1997_MCMCacceptance}.
    \item Chains must be mixing: We require Gelman-Rubin's $\hat{R}$ to be close to or below 1.01 \citep{GelmanRubin1992}. 
\end{itemize}

Finally, we trim the burn-in period of the chain, which we take to be 5 autocorrelation times, before evaluating any results. We then visually inspect the posterior as a corner plot, and draw 25 samples from the posterior and inspect the resulting spectra relative to the data before concluding that our chains have properly converged, a posterior predictive check.

\section{Results} \label{sec:results}

\begin{figure*}[t!]
    \centering                               
    \includegraphics[width=0.98\linewidth, trim={2.9cm 11.00cm 3cm 0.05cm}, clip]{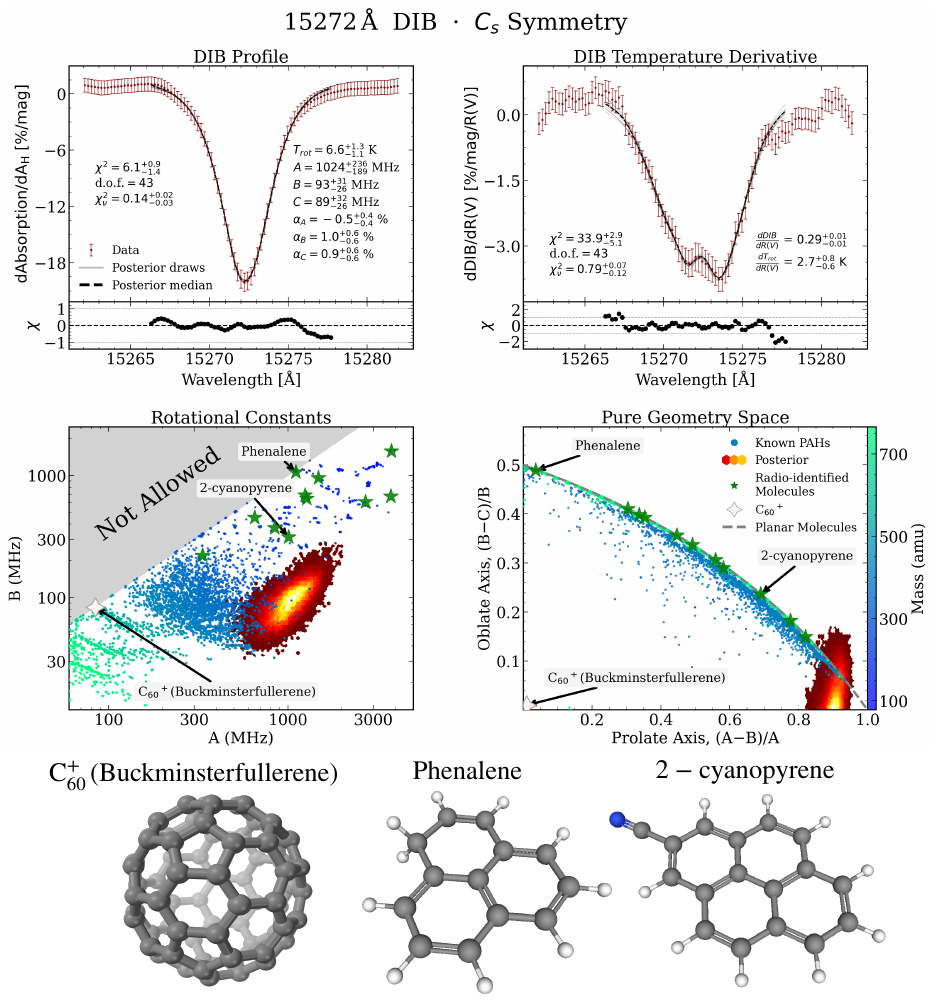}
    \caption{Our model of the \apDIBa provides an excellent fit to both the DIB profile and the temperature response profile. The inclusion of both the profile and temperature derivative breaks the degeneracy between rotational temperature and the full three-dimensional molecular geometry. The combined model and data quality enables joint measurements of molecular rotational constants, ro-vibrational couplings, rotational temperatures, and DIB responses to changes in the environment such as the change in DIB amplitude and temperature with $R(V)$ (see Table \ref{tab:results_Cs}). Comparing our posteriors to known PAHs, either from the NASA Ames PAH database or radio-identified ISM molecules, we observe that the \apDIBa carrier lies significantly away from most known PAHs in the space of the main rotational constants (A and B). In a pure geometric space, encoding only the oblateness and prolateness of our inferred carrier, we observe that the carrier must be significantly more prolate (rod/cigar-shaped) than most known candidates. We include three specific molecules, buckminsterfullerene, phenalene, and 2-cyanopyrene as a guide for how to interpret the two lower panels.}
    \label{fig:AB_chemistry_15272}
\end{figure*}

\begin{figure*}[t!]
    \centering                               
    \includegraphics[width=0.98\linewidth, trim={0cm 0.35cm 0cm 0.25cm}, clip]{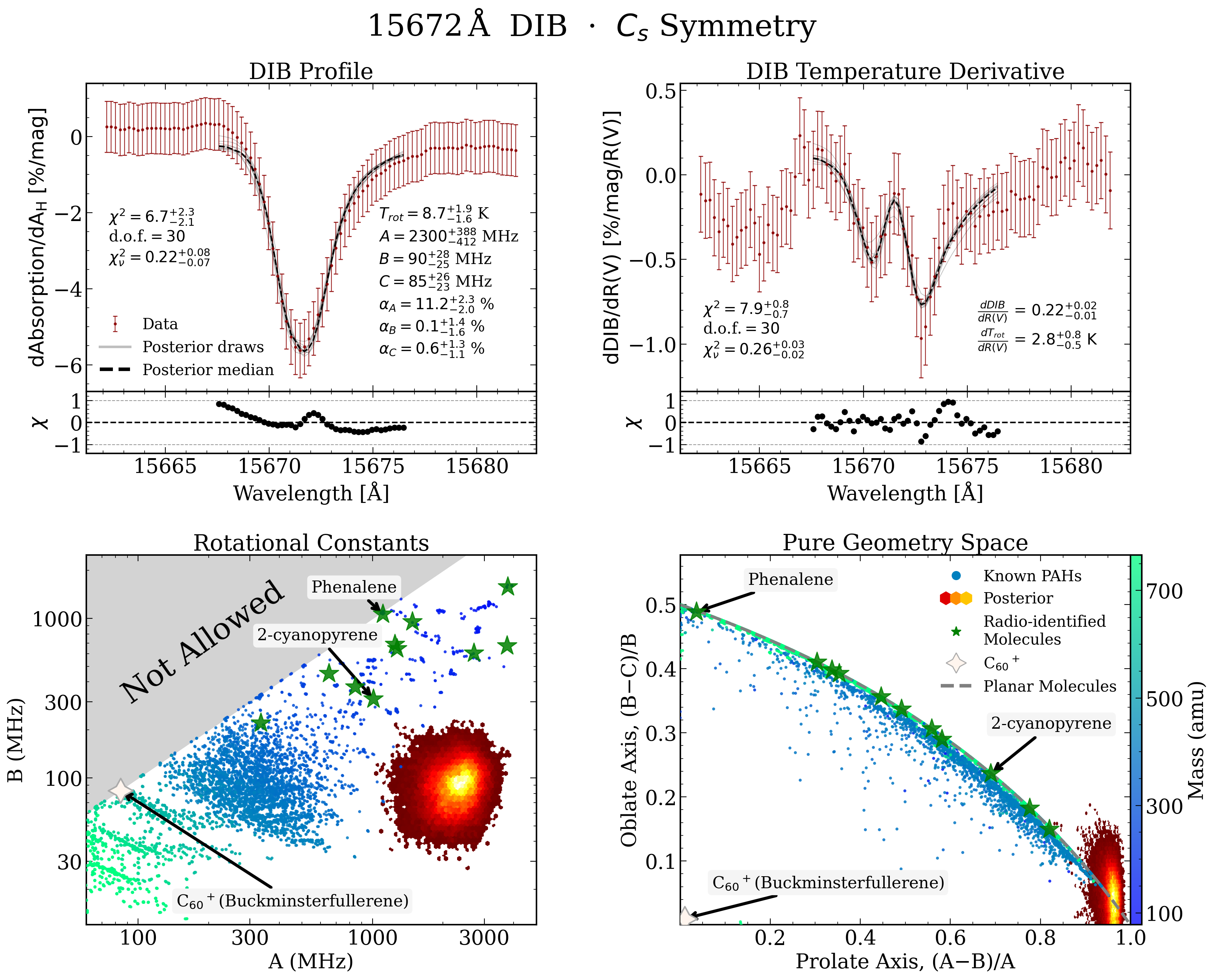}
    \caption{Our model of the \apDIBb also provides an excellent fit to both the direct profile and the temperature response profile, despite both being quite dissimilar from the \apDIBa. The carrier molecule of the \apDIBb has higher rotational constants than \apDIBvala, and must therefore be smaller (see Table \ref{tab:results_Cs}). Its high asymmetry is best explained by high ro-vibrational couplings. The inferred change in temperature with $R(V)$ is consistent with that inferred from the \apDIBa. Comparing our posteriors to known PAHs, the \apDIBb carrier molecule also lies significantly away from the reference PAHs in the space of the main rotational constants. In the pure geometric space, we observe that this carrier must also be significantly more prolate (rod/cigar-shaped) than the reference PAHs.}
    \label{fig:AB_chemistry_15672}
\end{figure*}

In \S\,\ref{sec:modmeth}, we introduced a physically-motivated model with 15 free parameters (9 nonlinear parameters for spectrum synthesis, 5 linear coefficients, and 1 nonlinear coefficient). In this section, we present the results of fitting our model (Table \ref{tab:results_Cs}) to the measured DIB profile and DIB $R(V)$-derivative for both the \apDIBa (Figure \ref{fig:AB_chemistry_15272}) and \apDIBb (Figure \ref{fig:AB_chemistry_15672}). We show that (1) the physically-motivated parameters take on physically-reasonable values, (2) the model-data fit is excellent, and (1) + (2) are true for the two different DIBs we studied, which have markedly different line profiles. Together, these results build confidence in the validity and utility of modeling measured DIB $R(V)$-derivative profiles in terms of DIB rotational temperature derivatives. 

\newcommand{\rchi}[1]{{\small $(#1)$}}
\begin{table}
    \caption{Marginal posteriors for physical parameters from fitting our ro-vibronic model to the \apDIBa and \apDIBb assuming $C_s$ symmetry.}
    \hspace{-34pt}
    \begin{tabular}{l@{\hspace{0pt}}c@{\hspace{10pt}}c}
        \hline\hline
         Properties & \apDIBa & \apDIBb \\
        \hline
        \multicolumn{3}{c}{~~~~~\textbf{Rotational}} \\
        $A~[\mathrm{MHz}]$ & $1024^{+236}_{-189}$ & $2300^{+388}_{-412}$ \\
        $B~[\mathrm{MHz}]$ & $93^{+31}_{-26}$ & $90^{+28}_{-25}$ \\
        $C~[\mathrm{MHz}]$ & $89^{+32}_{-26}$ & $86^{+26}_{-23}$ \\
        $100 (1 -\frac{A_{\rm{upper}}}{A_{\rm{lower}}})$~[\%] & $-0.52^{+0.39}_{-0.39}$ & $11.20^{+2.30}_{-2.05}$ \\
        $100 (1 -\frac{B_{\rm{upper}}}{B_{\rm{lower}}})$~[\%] & $1.01^{+0.62}_{-0.61}$   & $0.07^{+1.36}_{-1.58}$ \\
        $100 (1 -\frac{C_{\rm{upper}}}{C_{\rm{lower}}})$~[\%] & $0.89^{+0.61}_{-0.57}$  & $0.60^{+1.27}_{-1.10}$ \\
        $\kappa$               & $-0.993^{+0.008}_{-0.005}$ & $-0.996^{+0.004}_{-0.002}$ \\
        $\Delta$~[amu~\r{A}$^2]$ & $-280^{+320}_{-150}$        & $50^{+220}_{-180}$\\
        $\mu_b/\mu_a$          & $3.7^{+2.0}_{-1.2}$        & $0.41^{+0.20}_{-0.16}$ \\
        Axis ratio & $4.6^{+0.6}_{-0.5}$ & $7.1^{+1.2}_{-1.1}$ \\
        [6pt]
        \hline
        \multicolumn{3}{c}{~~~~~\textbf{Thermal}} \\[2pt]
        $T_{\mathrm{rot}}~[K]$  & $6.6^{+1.3}_{-1.1}$    & $8.7^{+1.9}_{-1.6}$  \\
        $\mathrm{d}T_{\mathrm{rot}}/\mathrm{d}R(V)~[K]$  & $2.7^{+0.8}_{-0.6}$ & $2.8^{+0.8}_{-0.5}$  \\
        [6pt]
        \hline
        \multicolumn{3}{c}{~~~~~\textbf{Miscellaneous}} \\[2pt]
        $\mathrm{d(DIB)/d}R(V)$~[\%] & $28.9^{+1.2}_{-1.3}$   & $22.0^{+1.9}_{-1.5}$  \\
        $\tau_\mathrm{Lorentz}$ [Å]     & $1.53^{+0.27}_{-0.34}$     & $0.16^{+0.15}_{-0.10}$ \\
        $\lambda_\mathrm{cen}$ [Å] & $15272.23^{+0.01}_{-0.01}$ & $15671.25^{+0.06}_{-0.06}$\\
        dDIB/dA$_\mathrm{h}$ $[\frac{m\mathrm{\mathring{A}}}{\mathrm{mag}}]$ & $841^{+45}_{-45}$ & $197^{+23}_{-23}$ \\
        [6pt]
        \hline
        \multicolumn{3}{c}{~~~~~\textbf{Goodness of Fit}} \\[2pt]
        $\chi^2$ (reduced) & $6.1^{+0.9}_{-1.4}$ \rchi{0.14^{+0.02}_{-0.03}}& $6.7^{+2.3}_{-2.1}$ \rchi{0.22^{+0.08}_{-0.07}} \\[4pt]
        $\chi^2_\mathrm{dT}$ (reduced) & $33.9^{+2.9}_{-5.1}$ \rchi{0.79^{+0.07}_{-0.12}} & $7.9^{+0.8}_{-0.7}$ \rchi{0.26^{+0.03}_{-0.02}} \\[4pt]
        $\chi^2_\mathrm{total}$ (reduced) & $40.8^{+3.2}_{-5.3}$ \rchi{0.44^{+0.04}_{-0.08}} & $14.5^{+2.6}_{-2.3}$ \rchi{0.23^{+0.04}_{-0.03}} \\
        [6pt]
        \hline
    \end{tabular}
    \label{tab:results_Cs}
\end{table}

From Figures \ref{fig:AB_chemistry_15272} and \ref{fig:AB_chemistry_15672} and Table \ref{tab:results_Cs} it is immediately clear that our fit qualities are strikingly good for both the direct DIB profiles and temperature derivatives, and capture their main qualitative features. All reduced $\chi^2$'s are significantly below 1, and visual inspection of both the fits and their residuals validate the excellent fit qualities. This in turn serves as an implicit validation of the adopted modeling framework, especially the assumption that the $R(V)$-derivative can be modeled as a linear combination of a change in DIB abundance and a change in rotational temperature. The only hint of a potential missing model parameter --- as determined by the structure of the residuals --- is a linear background trend for the \apDIBb profile, something which could reasonably be construed as a minor background artifact of the APOGEE reduction pipeline at these specific wavelengths. Further work could investigate the impact of more sophisticated background modeling. Additionally, the reduced $\chi^2$ being below 1 may indicate that future work should revisit the error model, especially after systematics like backgrounds are better handled.

In Appendix \ref{appsec:alternative_symmetry}, we show similar figures and results table for fitting our model while assuming a different symmetry point group, $C_{2v}$. These results are broadly consistent with those when assuming $C_{s}$-symmetry presented here, especially for the \apDIBb, which does not present strong evidence for or against either symmetry group. However, in the interest of a single unified model for both DIBs, $C_s$ provides a significantly better fit across the two DIBs, both in terms of $\chi^2$ and for qualitatively capturing the main features of the data. We thus limit the main text to the results assuming $C_s$ symmetry. We discuss the model comparison in depth in Appendix \ref{appsec:AIC_BIC}.

Having achieved such excellent goodness of fit across both DIBs and across both the direct and $R(V)$-derivative profiles provides a high level of confidence that the inferred posteriors over molecular and thermal properties are correct and meaningful. We discuss these in turn below. 

\subsection{Thermal Properties} \label{subsec:thermprop}

First, we present our inference about the thermal properties of the two DIB carriers, both the rotational excitation temperature, $T_{\rm{rot}}$, and how $T_{\rm{rot}}$ changes with changes in dust $R(V)$.

\subsubsection{Rotational Temperature $(T_{\rm{rot}})$}
One key advantage of our joint model of the DIB profile and DIB $R(V)$-derivative is its ability to reduce degeneracies between the rotational temperature and rotational constants (the size) of the DIB carrier. Our posteriors are $<2$~K wide, inferring $T_{\rm{rot}} = 6.6^{+1.3}_{-1.1}$~K for the \apDIBa and $T_{\rm{rot}} = 8.7^{+1.9}_{-1.6}$~K for the \apDIBb.

\centerwidetable
\begin{deluxetable*}{lcccccccc}
\setlength{\tabcolsep}{4pt}
\tablecaption{Rotational Constants and Rotational Temperatures of Detected Interstellar PAH Molecules \label{tab:radioPAHs}}
\tablewidth{0pt}
\tablehead{
    \colhead{Molecule} &
    \colhead{$A$} &
    \colhead{$B$} &
    \colhead{$C$} &
    \colhead{$T_\mathrm{rot}$} &
    \colhead{$\mu_b/\mu_a$\tablenotemark{a}} &
    \colhead{$N_\mathrm{C}$\tablenotemark{b}} &
    \colhead{Reference} \\
    \colhead{} &
    \colhead{[MHz]} &
    \colhead{[MHz]} &
    \colhead{[MHz]} &
    \colhead{[K]} &
    \colhead{} &
    \colhead{} &
    \colhead{}
}
\startdata
phenalene                  & 1108.124  & 1067.811  &  545.856 & $7.9 \pm 1.2$           & 0.5   & 13 & \citet{Cabezas2025AA}\\
cyanocoronene              &  333.853  &  221.270  &  133.108 & $6.05^{+0.38}_{-0.37}$  & 0.1   & 26 & \citet{Wenzel2025ApJ}\\
indene                     & 3775.038  & 1580.864  & 1122.248 & $8.55^{+0.22}_{-0.23}$  & 0.7   &  9 & \citet{Burkhardt2021}\\
2-cyanoindene              & 3754.400  &  675.991  &  574.982 & $5.64^{+0.78}_{-0.65}$  & 0.06  & 11 & \citet{Sita2022}\\
1-cyanonaphthalene         & 1478.848  &  956.784  &  580.989 & $8.9^{+0.3}_{-0.4}$     & 0.8   & 12 & \citet{McGuire2021}\\
2-cyanonaphthalene         & 2707.010  &  606.096  &  495.294 & $8.7^{+0.4}_{-0.4}$     & 0.2   & 12 & \citet{McGuire2021}\\
1-cyanopyrene              &  843.140  &  372.500  &  258.425 & $7.87^{+0.43}_{-0.40}$  & 0.5   & 18 & \citet{Wenzel2024Sci}\\
2-cyanopyrene              & 1009.194  &  313.135  &  239.043 & $7.90^{+0.53}_{-0.48}$  & 0     & 18 & \citet{Wenzel2025NatAs}\\
4-cyanopyrene              &  651.383  &  453.731  &  267.508 & $8.27^{+0.46}_{-0.44}$  & 0.4   & 18 & \citet{Wenzel2025NatAs}\\
1-cyanoacenaphthylene      & 1272.170  &  647.279  &  429.061 & 9\tablenotemark{c}      & 0     & 14 & \citet{Cernicharo2024}\\
5-cyanoacenaphthylene      & 1246.580  &  690.180  &  444.298 & 9\tablenotemark{c}      & 0.2   & 14 & \citet{Cernicharo2024}\\
1H-cyclopent[cd]indene     & 1804.613  & 1490.725  &  820.775 & 9\tablenotemark{c}      & 1.3   & 11 & \citet{Fuentetaja_2026_AA}\\
\enddata
\tablenotetext{a}{Values from theoretical electronic structure calculations (DFT), not measured.}
\tablenotetext{b}{Number of non-hydrogen (hetero)atoms, which includes the nitrogen carbon for cyano species.}
\tablenotetext{c}{Thermalization with translational temperature of TMC-1 assumed.}
\end{deluxetable*}

Our measured $T_{\rm{rot}}$ for both DIB carriers are entirely consistent with the rotational temperatures of PAHs measured in the radio, where tens to hundreds of pure rotational transitions are used to constrain the rotational temperature (Table \ref{tab:radioPAHs}). However, the measurements in Table \ref{tab:radioPAHs} are not an unbiased sample of molecular properties in the average molecular cloud or the diffuse ISM. All of the radio-detected PAHs to date come from specifically targeting a piece of the Taurus molecular cloud, TMC-1, which is favorable precisely because it has a low translational (kinetic) temperature ($\sim 9$K) and minimal velocity sub-structure, which minimizes Doppler line broadening.

This is consistent with results from the EDIBLES survey \citep[][who find temperatures between 4 and 28 K]{MacIsaac2022_EDIBLESV_rottemp_and_constants}, although their results are highly degenerate with the inferred rotational constants and assumed symmetry. Our inferred results are significantly\footnote{$\sim 4 \sigma$, dominated by their errors which are on the order of 5\,K.} lower than those of \citet{Cami2004_DIB_rot_temp} who find an average temperature of $23^{+6}_{-4}$\,K, but these results suffer from the same degeneracies between temperature, rotational constants, and assumed symmetry as mentioned above. Providing a portable framework to break or marginalize out these degeneracies is a key advance of our work.

Because many mechanisms for rotational (de-)excitation have timescales shorter than elastic collisions in the relevant densities for the ISM, we do not expect the rotational temperature of the DIB carriers to be fully equilibrated with the translational temperature of the local ISM \citep{DraineLazarian1998_AME,DraineLazarian1998_spinning}. Instead, rotation is typically sub-thermal. Observationally, we see in Table \ref{tab:radioPAHs} that $T_{\rm{rot}}$ measurements range from nearly equilibrated to the translational temperature of TMC-1 to rotational temperatures that are $\sim3.5$~K sub-thermal.

The lower limit on $T_{\rm{rot}}$ is set by the brightness temperature of the interstellar radiation field at the rotational level separation frequencies. For $\sim100-5000$~MHz, the ISRF is dominated by the cosmic microwave background $T_{\rm{CMB}} = 2.725$~K. Our inferred $T_{\rm{rot}}$ are $\gtrsim2.5\sigma$ above this lower limit of $T_{\rm{CMB}}$.
In summary, our $T_{\rm{rot}}$ measurements are consistent with physical expectations, falling above $T_{\rm{CMB}}$ and just below the typical translational temperatures of molecular clouds \citep[$T\sim10$~K]{Mathis_1983_AA}.

\subsubsection{$R(V)$-dependence of $T_{\mathrm{rot}}$}

From Equation \ref{eq:modelCs}, we can derive $\frac{dT_{\mathrm{rot}}}{dR(V)}$ from $\frac{\beta}{\gamma}$.\footnote{Since we are approximating the temperature derivative with finite difference steps, and must convert the response function to $R(V)$, the full equation is $\frac{dT_{\mathrm{rot}}}{dR(V)} = \frac{\Delta T\beta}{c_{R(V)}\gamma}$, where $\Delta T$ is the step size used in the finite difference calculation of the rotational response spectrum (0.05 K), and $c_{R(V)}=0.3$ is the linear conversion to go from the response variable of \cite{SaydjariGreen2026_DIBs_ApJ} to $R(V)$.} This means that the constants in our linear model provide the first measurements of how the rotational excitation temperature of DIB carriers varies with $R(V)$. We find that the inferred value for the \apDIBa and \apDIBb agree closely, yielding $\frac{dT_{\mathrm{rot}}}{dR(V)}=2.7^{+0.8}_{-0.6}$\,K and $\frac{dT_{\mathrm{rot}}}{dR(V)}=2.8^{+0.8}_{-0.5}$\,K, respectively. In \S \ref{subsec:isrf}, we discuss the interpretation of these in the context of changes in the interstellar radiation field. 

\subsection{Molecular Properties} \label{subsec:molprop}

Having presented our results on the thermal properties of the two DIB carriers, we now present our inferred molecular properties: geometry and rotational constants, ro-vibronic couplings, and dipole moment ratio.

\subsubsection{Geometry}

Since the rotational constants are inversely proportional to the moments of inertia for rotation around each axis ($A = \hbar^2/2I_A$, $I_A = \sum_i m_i r^2_{i,A}$), we can use our significant improvement on the rotational constant constraints (\S\,\ref{sec:compare_dT}) to learn about the geometry of the molecule giving rise to each DIB. In most projections, our inferred geometries are largely disjoint from the PAHs being explored theoretically and we believe our results motivate more focus on theoretical modeling of molecules in this part of parameter space, molecules which are highly prolate and (for the \apDIBa) non-planar.

\paragraph{\apDIBa} We find that $A \gg B \approx C$, indicating that the \apDIBa carrier is best described in the prolate limit. For asymmetric tops, Ray's asymmetry parameter $\kappa = (2B-A-C)/(A-C) \in [-1, 1]$ is one measure of how prolate (cigar-like, $-1$) or oblate (pancake-like, $+1$) a molecule is. For the \apDIBa carrier, our marginal posterior for Ray's asymmetry parameter is $\kappa = -0.993^{+0.008}_{-0.005}$.

In the prolate limit and under the assumption that the molecule has approximately uniform density, we can estimate the ratio of the lengths of the long and short ellipsoidal axes as $b/a = \sqrt{2A/B-1}$. We find $b/a = 4.6^{+0.6}_{-0.5}$ using B and $b/a = 4.7^{+0.6}_{-0.5}$ using C.

In the lower left panel of Figure \ref{fig:AB_chemistry_15272}, we show our posterior in A-B rotational constant space. To help guide interpretation in this space, we have added the measured rotational constants for 12 PAHs detected in the radio with 10s-100s of rotational transitions on sightlines in TMC-1. We also show rotational constants from theoretical calculations of (vibration-free) electronic ground state geometries for a range of PAHs in the NASA Ames PAH database \citep{Ricca_2025_NASA_Ames_PAH_DB}. We specifically identify in that database the one DIB carrier with strong laboratory confirmation, $C_{60}^+$ \citep{Foing_1994_Natur, Campbell_2015_Nature_C60plus_DIB}, as well as two other molecules spanning different geometries. The NASA Ames PAH database we show is not complete, but it populates the space and illustrates molecules that are the focus of astrochemical investigations. 

\begin{figure*}
    \centering                               
    \includegraphics[width=0.7\linewidth, trim={0cm 0.25cm 0cm 0.25cm}, clip]{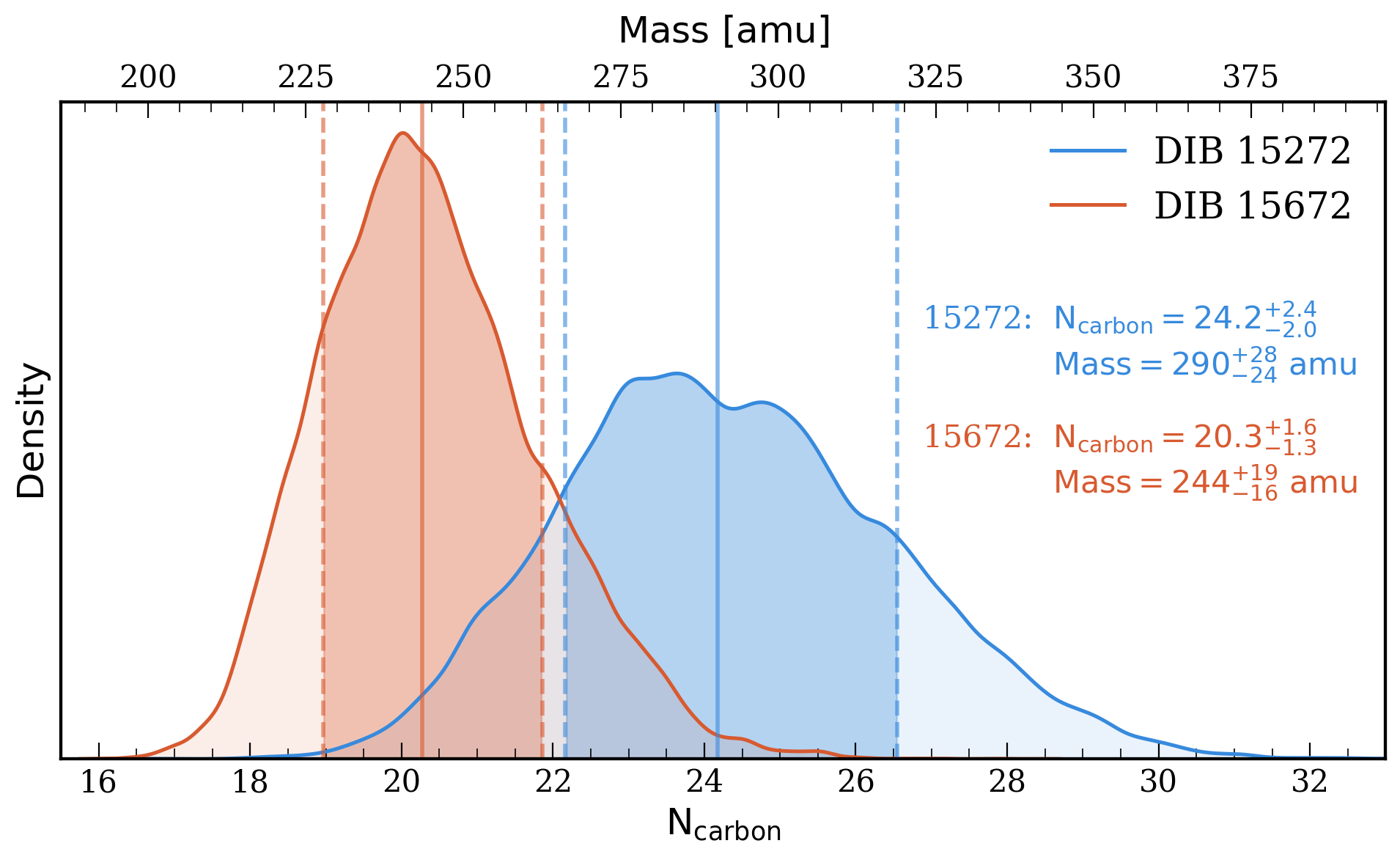}
    \caption{Posterior probability distributions for the number of carbon atoms ($N_\mathrm{carbon}$, lower axis) and total molecular mass (upper axis) of the carrier molecules of the \apDIBa (blue) and the \apDIBb (orange). We infer $N_\mathrm{carbon} = 24.2^{+2.4}_{-2.0}$ for the \apDIBa and $N_\mathrm{carbon} = 20.3^{+1.6}_{-1.3}$ for the \apDIBb. The relatively small uncertainties reflect the strength of the APOGEE data and our model. Each distribution is constructed by drawing samples from the MCMC posterior over the three principal asymmetric-top rotational constants $(A, B, C)$ and evaluating them through a linear extrapolation model fitted to rotational constants from the NASA PAH Database. The regression maps $\log_{10}(A, B, C)$ directly to molecular mass, allowing the full posterior uncertainty on the rotational constants to propagate to the molecular mass. Shaded regions mark the central 68\% credible interval; solid and dashed vertical lines indicate the posterior median and 16th/84th percentiles.  }
    \label{fig:num_carbons}
\end{figure*}

When color-coding the PAH database entries by total atomic mass, we see a smooth gradient with larger molecules towards the bottom left and smaller molecules to the upper right, as expected because the rotational constants are inversely proportional to the moments of inertia. This demonstrates that our posterior provides an approximate measurement of the mass of the molecule. By building a smooth extrapolant in A-B-C space from the PAH database, we obtain a realistic posterior on the mass ($290^{+28}_{-24}$ amu), which we can convert to a number of carbons ($24.2^{+2.4}_{-2.0}$) for the \apDIBa carrier molecule (Figure \ref{fig:num_carbons}). As shown in \S\,\ref{subsec:AME}, this molecule mass and shape is consistent with those postulated as an explanation for the anomalous microwave emission (AME) in Planck through their pure rotational transitions.

In this A-B space, our posterior is on the upper end of the mass range of radio-detected PAHs and on the lower end of the mass range for the NASA Ames PAH database. However, while the posterior has decent overlap with both comparison samples in terms of mass, our posterior is offset (down and to the right) from the main population of PAHs from both samples in the A-B space. While a few entries in the PAH database directly overlap the posterior, this AB space is only one 2D marginal of our posterior.

The A-B space is useful for comparing the sizes of molecules consistent with our posterior because both axes are ``extensive.'' It is also useful to view our posterior in a more ``intensive'' space -- one that normalizes by size to instead encode geometric properties of the molecules. We show such a space in the bottom right panel of Figure \ref{fig:AB_chemistry_15272}. The x-axis is (A-B)/A, which we term the ``prolate axis'' because it is 0 in the oblate limit and 1 in the prolate limit. The y-axis is (B-C)/B, which we term the ``oblate axis'' because it is 0 in the prolate limit and 1 in the oblate limit (1/2 for oblate planar molecules).

One benefit of this space is that it handles the limit of sphericity well, which is relevant because of detections of interstellar fullerenes. The rotational constants of planar rigid bodies must obey the perpendicular axis theorem, which constrains them to fall on the $y = \frac{1-x}{2-x}$ line (grey dashed) in the bottom right panel of Figure \ref{fig:AB_chemistry_15272}. Ray's asymmetry parameter increases monotonically along this line from $\kappa = -1$ at (1,0) to $\kappa = +1$ at (0,1/2). $\kappa$ has this behavior for all dilations of this surface, and thus becomes undefined at the origin, where spherical molecules map to in this space. In the bottom row of Figure \ref{fig:AB_chemistry_15272}, we show the structures of three representative molecules in the spherical ($C_{60}^+$), oblate (phenalene), and prolate (2-cyanopyrene) limits for comparison.

In this space, it is clear that the main probability density of our posterior is largely disjoint from the PAHs that have been radio-identified or are in the NASA Ames PAH database. This is because there are currently few PAHs in the comparison sets that are as prolate (have as large axis ratios) as our posterior and are interior to the line to which rigid planar bodies are constrained. The direction transverse to the planar molecule line encodes variation in a normalized form of the inertial defect $\Delta/I_C \in [-1, 1]$, where $\Delta = I_C - I_B - I_A$, $\Delta/I_C = 0$ for a planar molecule, and $\Delta/I_C = -1$ for a sphere. 

Because classical rigid bodies can only have $\Delta \leq 0$,\footnote{With $a_i, b_i, c_i$ the position of the atoms, and $m_i$ the masses. $\Delta \equiv I_c - I_a - I_b = \sum_i m_i\left(a_i^2+b_i^2\right) - \sum_i m_i\left(b_i^2+c_i^2\right) - \sum_i m_i\left(a_i^2+c_i^2\right) = -2\sum_i m_i c_i^2 \leq 0$, since all $m_i>0$.} all of the PAH database entries computed with atomic positions from a simple electronic structure calculation fall interior to or directly on (most of the entries) the planar line. Quantum (out-of-plane) zero-point motion can lead to small positive inertial defects $\sim0.1$~amu~\r{A}$^2$. This is the strong physical justification for the prior that we imposed on $\Delta/I_C$ in \S \ref{sec:PGOPHER}. This is the one dimension where the posterior has a small amount of probability at the (Gaussian) boundary of the prior, making interpreting the width of our posterior on $\Delta/I_C$ more difficult. However, without a prior on $\Delta/I_C$, the maximum likelihood mode of our posterior still strongly resembles the mode shown in the bottom right of Figure \ref{fig:AB_chemistry_15272}. Quantitatively, we find $\Delta = -280^{+320}_{-150}$~amu~\r{A}$^2$ or $\Delta/I_C = -0.05^{+0.06}_{-0.04}$, which are only $\sim1\sigma$ negative. However, the maximum of this posterior is significantly interior to the line for rigid planar bodies, which suggests non-planar character.

\paragraph{\apDIBb} Similar to the \apDIBa, we find the \apDIBb is highly prolate, with $A \gg B \approx C$ and $\kappa = -0.996^{+0.004}_{-0.002}$. We find axis ratios in the prolate limit of $b/a = 7.1^{+1.2}_{-1.1}$ using B and $b/a = 7.3^{+1.3}_{-1.1}$ using C. In A-B space (Figure \ref{fig:AB_chemistry_15672}, bottom left), the \apDIBb posterior is offset even further down and to the right, making it fully disjoint from both of the populations of comparison molecules. This posterior is also shifted towards lower mass, $244^{+19}_{-16}$ amu or $20.3^{+1.6}_{-1.3}$ carbons, compared to the \apDIBa carrier, as can be seen in Figure \ref{fig:num_carbons}. In the ``intensive''-space (Figure \ref{fig:AB_chemistry_15672}, bottom right), the mode of the posterior falls close to the planar rigid body line, with large wings on either side, not making any determination of planarity (or lack there of). The marginals are $\Delta = 50^{+220}_{-180}$~amu~\r{A}$^2$ and $\Delta/I_C = 0.01^{+0.03}_{-0.03}$.

\subsubsection{Ro-vibronic Coupling} \label{sec:rovib}

Because we are modeling the DIB line profile as being driven by rotational transitions on top of a vibronic (vibrational and/or electronic) transition, we are sensitive to the shape of the DIB carrier molecule both in the upper and lower state of the vibronic transition. Because of the additional vibrational motion in the upper state, intuition from simple diatomic molecules predicts the moments of inertia to be increased in the upper state, and thus the rotational constants in the upper state to be decreased. This change in rotational constant of the upper state is said to be the result of ``ro-vibronic coupling.''

Given our model parameterization, we can express for each axis the effect of ro-vibronic coupling as a percent change in the upper state rotational constant compared to the lower state rotational constant (e.g., $100\times(1-\frac{A_\mathrm{upper}}{A_\mathrm{lower}}) \%$). For pure ro-vibrational coupling, the change in the upper state rotational constant is generally parameterized by the rotation-vibration coupling constant $\alpha_e$ such that $A_\nu$, the rotational constant as a function of vibrational quantum number $\nu$ and equilibrium rotational constant $A_e$ is given by
\begin{ceqn}
\begin{align} \label{eq:rovibdef}
 A_\nu = A_e - \alpha_e (\nu+1/2).
\end{align}
\end{ceqn}
Because $\alpha_e$ generally increases with $A_e$, for example $\alpha_e \propto A_e^{3/2}$ for a diatomic in a Morse potential, it is often more useful to compare $\alpha_e/A_e$ between molecules. Our parameterization maps to the usual rotation-vibration coupling constant as $\alpha_A = 1 - A_{\rm{upper}}/A_{\rm{lower}} = \alpha_{e,A}(\nu + 1/2)/A_e$, where the last equality is only under the same assumptions as Equation \ref{eq:rovibdef}. While we expect that the DIB transition has electronic character, it is useful for comparison to note the extra factor of $\nu+1/2$ (3/2, 5/2, etc.) in comparison to tabulated $\alpha_e$ values.

\begin{deluxetable}{lcccc}
\setlength{\tabcolsep}{2pt}
\tablecaption{Literature Ro-vibronic Couplings in Selected PAHs and PAH Analogs \label{tab:roviblit}}
\tablewidth{0pt}
\tablehead{
    \colhead{Molecule} &
    \colhead{$100\left(1-\frac{A_{\rm{upper}}}{A_{\rm{lower}}}\right)$} &
    \colhead{$100\left(1-\frac{B_{\rm{upper}}}{B_{\rm{lower}}}\right)$} &
    \colhead{$100\left(1-\frac{C_{\rm{upper}}}{C_{\rm{lower}}}\right)$} &
    \colhead{Reference} \\
    \colhead{} &
    \colhead{[\%]} &
    \colhead{[\%]} &
    \colhead{[\%]} &
    \colhead{}
}
\startdata
\multicolumn{5}{c}{\textbf{Vibrational Transitions}} \\
\tableline
quinoline (C$_{9}$H$_7$N)   & 0.12  & -0.03  & -0.08  & \citet{pirali2015rotation}, $\nu_{45}$\tablenotemark{a} \\
isoquinoline (C$_{9}$H$_7$N)& 0.02  & 0.00  & -0.03  & \citet{goubet2014far} \\
azulene (C$_{10}$H$_8$)     & 0.01  & 0.02   & -0.02  & \citet{goubet2014far} \\
\tableline
\multicolumn{5}{c}{\textbf{Electronic/Vibronic Transitions}} \\
\tableline
pyrene (C$_{16}$H$_{10}$) & 0.86  & 0.90  & 0.89  & \citet{baba2009vibrational} \\
perylene (C$_{20}$H$_{12}$) & 1.35  & -1.41   & -0.41  & \citet{kowaka2010ultrahigh} \\
pentacene (C$_{22}$H$_{14}$) & -1.00 & 0.65   & 0.50  & \citet{heinecke1998laser} \\
fluorene (C$_{13}$H$_{10}$) & 3.37 & -1.14   & -0.15  & \citet{yi2006rotationally} \\
carbazole (C$_{12}$H$_9$N) & 0.12 & 1.32   & 1.08  & \citet{yi2006rotationally} \\
dibenzofuran (C$_{12}$H$_8$O) & 0.93 & 1.11   & 1.07  & \citet{yi2006rotationally} \\
1-aminonaphthalene (C$_{10}$H$_9$N) & 1.37 & -0.26   & 0.30  & \citet{berden1996high}, $865$ cm$^{-1}$ \\
\enddata
\tablenotetext{a}{If more than one vibrational or vibronic transition is treated in the reference, we specify which transition is quoted in the reference column.}
\end{deluxetable}

For the \apDIBa, we find no statistically significant ($\gtrsim2\sigma$) changes in the rotational constants between the upper and lower states along any axis (Table \ref{tab:results_Cs}). For the \apDIBb, we find a $5\sigma$ preference for a reduction along the A axis of $11.2^{+2.3}_{-2.1}\%$ despite the prior, and no statistically significant coupling along the B and C axes. These posteriors suggest that the (average squared) mass displacement in the upper state is primarily transverse to the A axis, the axis along which the molecule is most elongated.

The more significant ro-vibronic coupling for the \apDIBb compared to \apDIBa is consistent with the larger observed asymmetry in its DIB line profile, which has a heavy tail toward longer wavelengths. We provide \href{https://astrockragh.github.io/project/molecule_simulator/}{an online simulator tool} to help readers gain intuition that this asymmetric tail is a feature associated with a reduction in the upper state rotational constant, especially along the axis with the largest rotational constant. Attempts to fit the \apDIBb with equal rotational constants in the upper and lower state have large residuals and are unable to reproduce the observed DIB line profile, suggesting ro-vibronic coupling is the only way within our model to produce the observed line profile asymmetry. We explore the consequences of not allowing changes in molecular geometry between the excited and lower states in Appendix \ref{appsec:bias_width_modeling_choices}.

Literature measurements of ro-vibronic couplings are less prevalent than ground state rotational constants, because many rotational studies and instrumentation focus on the electronic and vibrational ground state of a molecule only. Standard theoretical calculations struggle to model the vibrational modes of molecules with $>12$ atoms, except in cases of high symmetry, which also limits the availability of theoretical upper state rotational constants for comparison to our measurements. However, we show a limited sample of ro-vibronic couplings in Table \ref{tab:roviblit} for comparison.

The selected purely ro-vibrational transitions of large PAH analogs show $\sim0.01$ to at most $\sim0.1\%$ changes in the rotational constants between the upper and lower states. Percent-level changes in rotational constants are observed for some of the selected ro-vibronic transitions in PAH analogs (e.g., fluorene, perylene, 1-aminonaphthalene). This suggests that our measurement of a $\sim10\%$ change in A for \apDIBb is evidence for electronic character in that DIB transition. A coupling of $\sim10\%$ is large relative to these literature ro-vibronic transitions, but this discrepancy could be explained by the uncertainties on our fit value, the incompleteness of the analogs selected, or by the DIB transition being associated with an electronic transition to a higher excited state. 

\subsubsection{Dipole Moment Ratio} \label{sec:dipoleMoment}

Because we model the DIB carrier as a molecule with $C_s$ symmetry, there are two non-zero dipole moments through which rotational transitions of the molecule can be driven. We chose a convention such that the a-axis is the $C_s$ symmetry axis and the b-axis is the other in-plane axis. In this convention, $\mu_b/\mu_a \rightarrow 0$ as the molecule becomes more symmetric $C_s \rightarrow C_{2v}$.

We find $\mu_b/\mu_a = 3.7^{+2.0}_{-1.2}$ for the \apDIBa and $\mu_b/\mu_a = 0.41^{+0.20}_{-0.16}$ for the \apDIBb. These posteriors are broadly consistent with literature values from radio-detected PAHs in Table \ref{tab:radioPAHs}, and help further distinguish the different carrier identities of the \apDIBvala and \apDIBvalb DIBs. Future work using DIB catalogs with a larger sample size may improve the precision of this measurement so that it is sufficiently constraining to further guide vetting of DIB carrier candidates.

\subsection{Other Fit Parameters} \label{subsec:otherfit}

In this section, we describe the remaining fit parameters (or their combinations) to which we ascribe physical meaning. Physical interpretation can be attributed to all fit parameters except for the constant background offset terms in Equation~\ref{eq:modelCs}. Given the uncertainties in the calibration baseline of the spectra, we view these constant offsets as nuisance parameters reflecting only issues with instrumental calibration.

\subsubsection{Lorentzian Broadening} \label{subsec:lorentz}

Adding a free Lorentzian broadening parameter significantly improves the quality of the fit, with $\Delta\chi^2 = 6.73$ for the \apDIBa ($\Delta\chi^2 = 1.19$ for \apDIBvalb) with the inclusion of this single additional parameter. We take this as evidence that there are physical sources of broadening, discussed below, contributing to our observed spectra that are distinct from the profile broadening accessible through increasing $T_{\rm{rot}}$ or changing the rotational constants. However, when Lorentzian broadening is neglected, we observe that a combination of $T_{\rm{rot}}$ and the rotational constants attempt to partially compensate and become systematically overestimated by $30$--$70\%$ for the \apDIBa (see Appendix \ref{appsec:bias_width_modeling_choices} for an in-depth analysis). The Lorentzian component is therefore necessary for unbiased inference of the carrier's thermal properties.

We consider three possible causes of the Lorentzian broadening: (1) velocity dispersion in clouds along each LOS, (2) uncertainty in the per-LOS DIB velocities, and (3) lifetime broadening of the ro-vibronic transition.

If we assume the broadening is dominated by velocity dispersion along each LOS, we can convert the inferred Lorentzian FWHM broadening $\Delta\nu$ into a typical velocity dispersion $\Delta v$ from the fractional linewidth, given the central wavenumber of the DIB transition $\tilde{\nu}_0$. Because this is a Lorentzian FWHM, rather than a Gaussian FWHM more typically used to model velocity dispersions, the inferred $\Delta v$ corresponds to the assumption that the DIB velocities follow a Cauchy distribution along the LOS, which can be approximated in theory for power-law ISM turbulence.
\begin{equation} \label{eq:velDispersion}
\Delta v \, [\mathrm{km\,s^{-1}}] = \frac{\Delta\nu \, [\mathrm{cm^{-1}}]}{\tilde{\nu}_0 \, [\mathrm{cm^{-1}}]} \cdot c
\end{equation}
Equation \ref{eq:velDispersion} gives $\Delta v = 30^{+5}_{-7} \mathrm{~km\,s^{-1}}$ for the \apDIBa and $\Delta v = 3^{+3}_{-2} \mathrm{~km\,s^{-1}}$ for the \apDIBb. These (FWHM) velocity dispersions are comparable to those found by \ion{H}{1} surveys \citep{Kalberla_2009_ARAA} for the CNM ($4 \mathrm{~km\,s^{-1}}$) and WNM ($24 \mathrm{~km\,s^{-1}}$), the phases of the ISM most likely to host DIB carriers. We note that the velocity broadenings do not need to be the same, since they are not \textit{a priori} guaranteed to reside in the same environment.

As described in \S\,\ref{sec:data}, we combine $\sim10^5$ LOS to obtain the average DIB spectrum and $R(V)$-derivative spectrum. Errors on the velocity shift applied to each LOS prior to this combination will lead to broadening similar to that described above. In contrast, this source of ``velocity dispersion'' is not intrinsic to ISM, but a reflection of our measurement uncertainty on the per LOS DIB velocity. Further, this apparent ``velocity dispersion'' would enter at the stage where many LOS are combined, and would not be present in individual LOS. For the DIB measurements used in this work, the median velocity precision for the DIB velocity was $10.7 \mathrm{~km\,s^{-1}}$.

We can also convert our inferred Lorentzian broadening into a characteristic upper state lifetime via the time-energy uncertainty relation,
\begin{equation}
    \tau_\mathrm{life} \, [\mathrm{s}] = \frac{1}{2\pi c \cdot \Delta\nu  \, [\mathrm{cm^{-1}}] },
    \label{eq:lifetime}
\end{equation}
giving $\tau_\mathrm{life} = 8^{+2}_{-1}~\mathrm{ps}$ for the \apDIBa and $\tau_\mathrm{life} = 80^{+130}_{-40}~\mathrm{ps}$ for the \apDIBb. This lifetime can be compared to the characteristic timescales of rotational, vibrational, and electronic transitions. Rotational state lifetimes in the ISM are typically of order $10^{-3}$--$1~\mathrm{s}$, set by the low ambient radiation field and slow collisional de-excitation at low densities, and are many orders of magnitude longer than $\tau_\mathrm{life}$ \citep{Bernath2020_book}. Vibrational state lifetimes are shorter, typically of order $10^{-3}$--$10^{-1}~\mathrm{s}$, but still far longer than the inferred $\tau_\mathrm{life}$. Electronic state lifetimes, by contrast, are typically of order $1$--$100~\mathrm{ns}$ for dipole-allowed transitions, and can be as short as $\sim 1~\mathrm{ps}$ \citep{Marciniak2015_fastDIB_decays}. If the Lorentzian broadening arises from lifetime broadening, the inferred $\tau_\mathrm{life} \sim 10-100~\mathrm{ps}$ would suggest that the transition is electronic in nature, consistent with measurements of the ro-vibronic coupling in \S\,\ref{sec:rovib}. For a PAH carrier, ultrafast internal decay from excited electronic states on picosecond timescales is well established, and is fully consistent with the broadening we observe \citep{Zhao2004_fastDIB_decays, Marciniak2015_fastDIB_decays}. 

We expect that the Lorentzian broadening required in our fit has contributions from all three of the effects discussed above. However, we have demonstrated that even if only one effect were dominant, the scale of the broadening we require is entirely physical under each mechanism.

\subsubsection{Central Wavelength Offset}

Because the nominal central wavelength of each DIB transition, 15272.25 $\pm$ 0.08\,\r{A} and 15671.5 $\pm$ 0.6\,\r{A}, were set by simply fitting the observed wavelengths toward the Galactic anti-center \citep{Saydjari_APOGEE_DIB_unpub}, we allow an offset to the central wavelength of each DIB transition to be a free parameter in our fits. We find $\Delta\lambda_\mathrm{cen} = -0.02 \pm 0.01$ \r{A} for the \apDIBa and $\Delta\lambda_\mathrm{cen} = -0.25 \pm 0.06$ \r{A} for the \apDIBb. While the \apDIBa has a $\Delta\lambda_\mathrm{cen}$ consistent with no wavelength offset, the \apDIBb wavelength offset is $\sim4\sigma$. To first order, this result for the \apDIBb reflects the fact that \citet{Saydjari_APOGEE_DIB_unpub} used Gaussian centroids but the \apDIBb is asymmetric (see Figure \ref{fig:AB_chemistry_15672}). We note that the offset in the central wavelength for the \apDIBb is consistent with the uncertainties of \citet{Saydjari_APOGEE_DIB_unpub}.

While some DIB studies use parametric asymmetric line shapes, the lineshape is a complex function of the rotational constants. Thus, the $\Delta\lambda_\mathrm{cen}$ measured in this work via a forward model of the rotational substructure of the DIB lineshape represents our best inference on the wavelength of the underlying rotation-free vibronic transition. Precise and accurate central wavelengths for DIB transitions are important for comparisons of their relative velocities and comparisons to laboratory measurements of candidate DIB carriers. We find that the central wavelengths are 15272.23 $\pm$ 0.01 \r{A} for the \apDIBa and 15671.25 $\pm$ 0.06 \r{A} for the \apDIBb.

\subsubsection{Extinction and $R(V)$-Dependence of Equivalent Width}

The value of the scalar $\gamma$ in Equation \ref{eq:modelCs} can be directly interpreted as the change in the equivalent width (EW) of the DIB with increasing extinction. This value was also computed by \citet{SaydjariGreen2026_DIBs_ApJ} for the \apDIBa. They found a slope of $801\pm22\,\mathrm{mÅ/mag}$ with respect to H-band extinction ($A_H$) without corrections for variations in the dust extinction curve shape. When including a linear dependence on $R(V)$ and 3 beyond-$R(V)$ extinction curve shape parameters, they found $891\pm24\,\mathrm{mÅ/mag}$. Since our linear model includes a strength parameter for the line profile with respect to both extinction and $R(V)$, we expect our $\gamma$ to be situated between the two values above. We find $841\pm45\,\mathrm{mÅ/mag}$ for the \apDIBa, consistent with both estimates at the $1\sigma$ level, and with a central value situated in between the two, as expected. For the \apDIBb, we find $197\pm23\,\mathrm{mÅ/mag}$.

We can also ask how much the DIB strength (EW) changes in response to changes in dust $R(V)$ by taking the ratio of the linear coefficients in front of the DIB profiles in Equation \ref{eq:modelCs} and applying the conversion factor from $x_1$ in \citet{Green_2025_ApJ} to $R(V)$. We report this as a fractional change in the DIB EW per unit $R(V)$ that we denote $\mathrm{d(DIB)/d}R(V)$. We find a $+28.9^{+1.2}_{-1.3}$~\% change for \apDIBa and $+22.0^{+1.9}_{-1.5}$~\% change for \apDIBb. Under our sign convention for absorption being positive EW, this means these two DIBs strengthen with increasing $R(V)$. As shown in \citet{SaydjariGreen2026_DIBs_ApJ}, not all DIBs share this sign for $\mathrm{d(DIB)/d}R(V)$, so these measurements at least qualitatively provide an axis for further subdividing DIBs. Careful quantitative measurements like those made here may also provide an important observational constraint when evaluating detailed DIB carrier formation theories.

\section{Discussion}
\label{sec:discussion}

These remarkable results encourage further exploration and contextualization. We first discuss the improvements delivered by joint fits with the $R(V)$-derivative in contrast to fitting only the DIB profile. Then we demonstrate that the pure rotational spectra of inferred molecules are consistent with measurements of the Anomalous Microwave Emission.

\subsection{Impact of the $R(V)$-Derivative} \label{sec:compare_dT}

\begin{figure*}
    \centering
    \includegraphics[width=0.7\linewidth, trim={0cm 0.2cm 0cm 0.0cm}, clip]{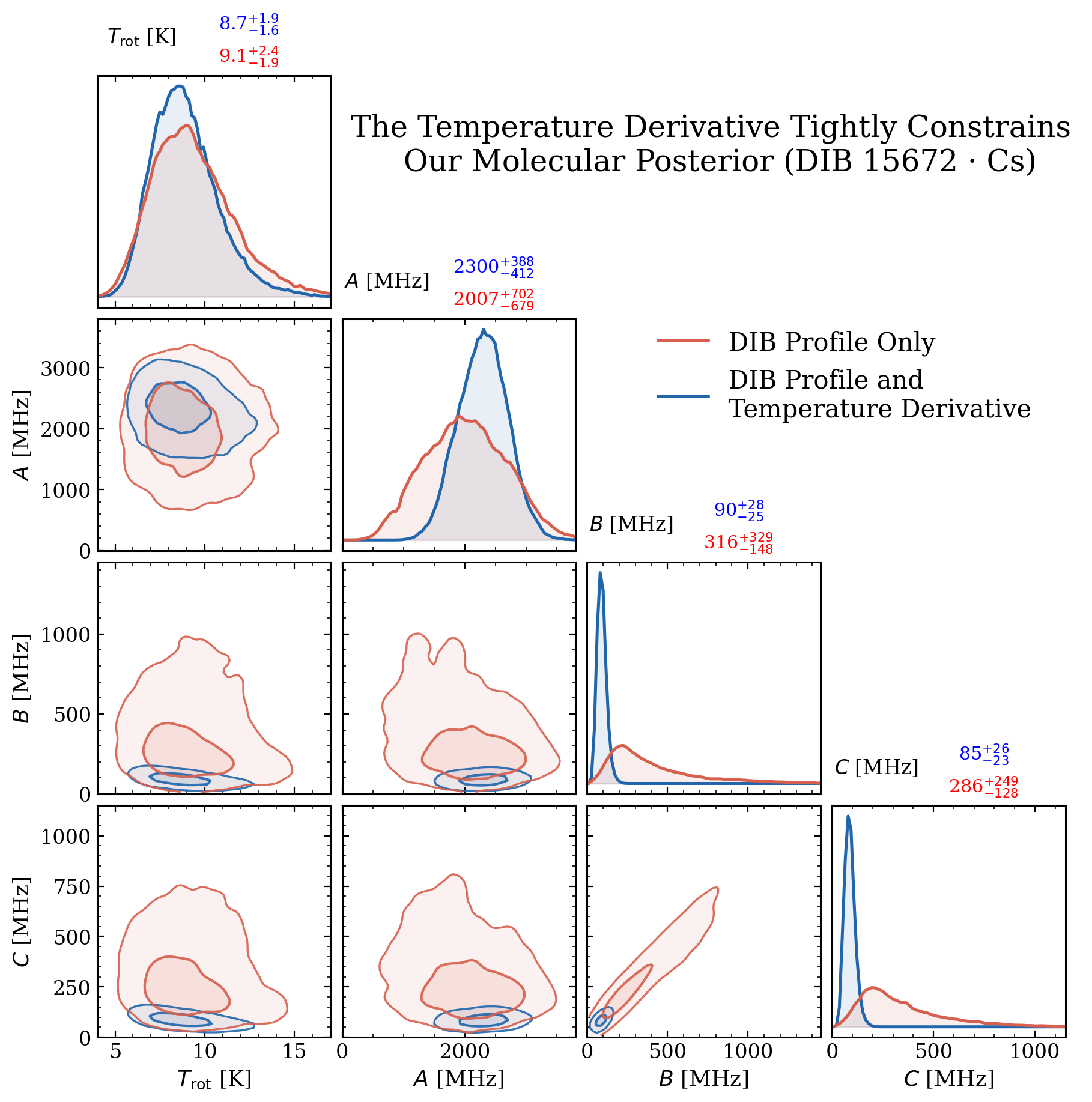}
    \caption{The posterior over a subset of our model parameters for a fit only to the DIB profile (red) and for a joint fit to the DIB profile and its $R(V)$ derivative, modeled as a temperature derivative (blue) for the \apDIBb. Both fit the DIB profile equally well, but it is only by modeling and fitting the temperature derivative of the DIB that we can actually constrain the full geometry and temperature of the DIB carrier.}
    \label{fig:direct_dT_compare}
\end{figure*}

One of the novel aspects of this work is the introduction of the $R(V)$ derivative of the DIB profile, including both its interpretation and its use in improving constraints on the properties of DIB carriers. In this section, we use our forward modeling framework to directly compare the constraining power of the usual DIB profile versus the constraining power from using both the DIB profile and its $R(V)$ derivative (see Figure \ref{fig:direct_dT_compare} for the \apDIBb and Appendix \ref{appsec:inertial_defect_prior} for a deeper exploration). Here we have smoothed the posteriors to display them on the same scales (see Appendix \ref{appsec:cornerplots} for the un-smoothed posterior from our fiducial model). 

When we only forward model the DIB profile, the constraining power over temperature and rotational constants goes down significantly. If we do not impose a prior on the inertial defect (explored more in Appendix \ref{appsec:inertial_defect_prior}), there is no constraining power in the direct profile over two out of three of the rotational constants. For the \apDIBa, only $C$ and $T_{\rm{rot}}$ can be meaningfully constrained, and for the \apDIBb, only $A$ and $T_{\rm{rot}}$ can be meaningfully constrained, although each of these constants has roughly twice the uncertainty of the fits using the $R(V)$-derivative.

To interpret why $C$ (for the \apDIBa) and $A$ (for the \apDIBb) are the constants which can be constrained with only the profile, we consider the main features of each DIB.

For the \apDIBa, the main feature to fit is the width of the profile. To see why this implies that $C$, the smallest rotational constant (axis with largest moment of inertia), is the constant that is well constrained, consider the simple rigid rotor approximation. When there is only one rotational constant and a fixed temperature, the angular momentum quantum number with the highest population is given by $J_{\rm{max}} = \sqrt{kT_{\rm{}rot}/2C}-1/2$. Clearly this is inversely proportional to the square root of the rotational constant, larger for smaller rotational constants. In other words, the smaller $C$, the higher the density of states between which rotational transitions are possible. While only total angular momentum is a good quantum number for an asymmetric molecule and angular momentum is mixed between all axes, it is the intuition that the density of states is more sensitive to the smallest rotational constant that explains why $C$ is well constrained.

For the \apDIBb, the main feature to fit is the asymmetry in the profile, and, to a lesser extent, the width. The asymmetry arises because the rotational constants change between the ground and excited states. To see how this brings in $A$, treat the molecule as a near-prolate symmetric top with rotational energy $E \approx \bar{B}J(J+1) + (A-\bar{B})K_a^2$, where $\bar{B}=(B+C)/2$ and $K_a$ denotes the projection of the angular momentum onto the axis with the smallest moment of inertia. When $K_a$ stays fixed in the transition and the constants stay the same, the term $(A-\bar{B})K_a^2$ cancels, the sub-bands of all $K_a$ overlap, and the profile carries only very little information on $A$, just as for the symmetric profile of the \apDIBa. When the constants change, each sub-band shifts by $\Delta(A-\bar{B})K_a^2$, always toward the same side, and the profile skews. The large $\Delta A/A$ we find makes this the dominant source of the asymmetry. The extent of the skewed wing then mainly fixes the product of $\Delta A/A$ and $T_{\rm{}rot}$, while $A$ itself sets how the angular momentum divides between the $a$-axis and the other two axes, and through that, the shape of the wing.

When we also forward model the $R(V)$ derivative, the $T_{\rm{rot}}$ posterior for the \apDIBb tightens, and the posterior over B and C becomes meaningfully constrained. We note that our fiducial posterior overlaps the broader posterior from forward modeling only the DIB profile. In summary, the significant reduction in the posterior area shown in Figure \ref{fig:direct_dT_compare} demonstrates the improvement we introduce by modeling the $R(V)$ derivative of the DIB profile.

\subsection{Connection to the Interstellar Radiation Field} \label{subsec:isrf}

To better understand what may cause the change in rotational temperature with variation in dust extinction curve $R(V)$, we turn to the interstellar radiation field (ISRF). Recent maps of the ISRF \citep{Bish_2026_arXiv,Lomeli_2026_arXiv} obtained by radiative transfer of O-stars from Gaia through 3D dust maps observe that the ISRF strength is positively correlated with dust $R(V)$ for low ISRF strengths, $u < G_0$ \citep[Figure 9 in ][]{Bish_2026_arXiv}, where $G_0$ is the ISRF reference value defined by \citet{Draine_1978_ApJS}. They speculate that the mechanism for this correlation could be destruction of nano-grains/2175 \r{A} bump carriers, as hypothesized by \citet{Zhang_RVPAH_2025}. From this correlation, we can measure $dR(V)/d \log_{10}u \approx 1.1 \pm0.1$ ($0.85 \pm 0.1$ from \citet{Lomeli_2026_arXiv}). This allows us to translate dust extinction curve $R(V)$ as a rough proxy for the ISRF strength. We use this proxy instead of the aforementioned ISRF maps because those models are limited to much smaller volumes ($<1.25$~kpc) than our sample (which reaches $\gtrsim 4$~kpc).

While there are limitations to ISRF maps, especially at the highest dust densities, this rough $dR(V)/d \log_{10}u$ can be used to translate observed correlations between the thermal dust temperature from Planck ($T_{\rm dust}$) and $R(V)$, for example as measured in \citet{Hobson_Ritz_2026_AJ}, in terms of the dependence of $T_{\rm dust}$ on the ISRF, which reproduces the well-established $T_{\rm dust} \propto u^{1/6}$ (Draine, Eq 24.19). The dependence of the rotational temperature on the ISRF is far more complicated, and involves competing effects that may trade off in different ISM conditions \citep{DraineLazarian1998_spinning}. This makes a measurement of this dependence even more valuable. By combining our $\frac{dT_{\mathrm{rot}}}{dR(V)}/T_{rot}$ with the $dR(V)/d \log_{10}u$ estimated above, we find $T_{\mathrm{rot}} \propto u^{0.20\pm0.04}$ ($\approx u^{1/5}$) for the \apDIBa and $u^{0.15^{+0.03}_{-0.02}}$ ($\approx u^{1/7}$) for the \apDIBb. Using \citet{Lomeli_2026_arXiv} instead gives $u^{0.15^\pm0.03}$ ($\approx u^{1/7}$) and $u^{0.12\pm0.02}$ ($\approx u^{1/8}$), respectively. There are clearly large systematic uncertainties in our recovered slope based on the ISRF map we use, but on average the slope we recover is consistent with or shallower than the thermal dust temperature scaling $T_{\rm dust} \propto u^{1/6}$.

Given that our sightlines only sample changes in $R(V)$ of order unity, we caution that our measurement does not have a large lever arm on the fractional change in $T_{\mathrm{rot}}$ given that $\frac{dT_{\mathrm{rot}}}{dR(V)} \approx 2.7$~K. Interpreting this value in terms of the physical mechanisms responsible will involve more detailed modeling of the ISM conditions (e.g. density, ISRF strength) where given DIB carriers reside, such as \citet{Zhao_2026_AA}. Preliminary experiments with SpyDust \citep[][, v1.3.2]{Zhang_2025_JCAP}, which numerically balances the competing physical mechanisms and computes $T_{\mathrm{rot}}$, suggests that the range of exponents we find are not unreasonable.

\subsection{Anomalous Microwave Emission} \label{subsec:AME}
 
\begin{figure*}
    \centering
    \includegraphics[width=0.9\linewidth]{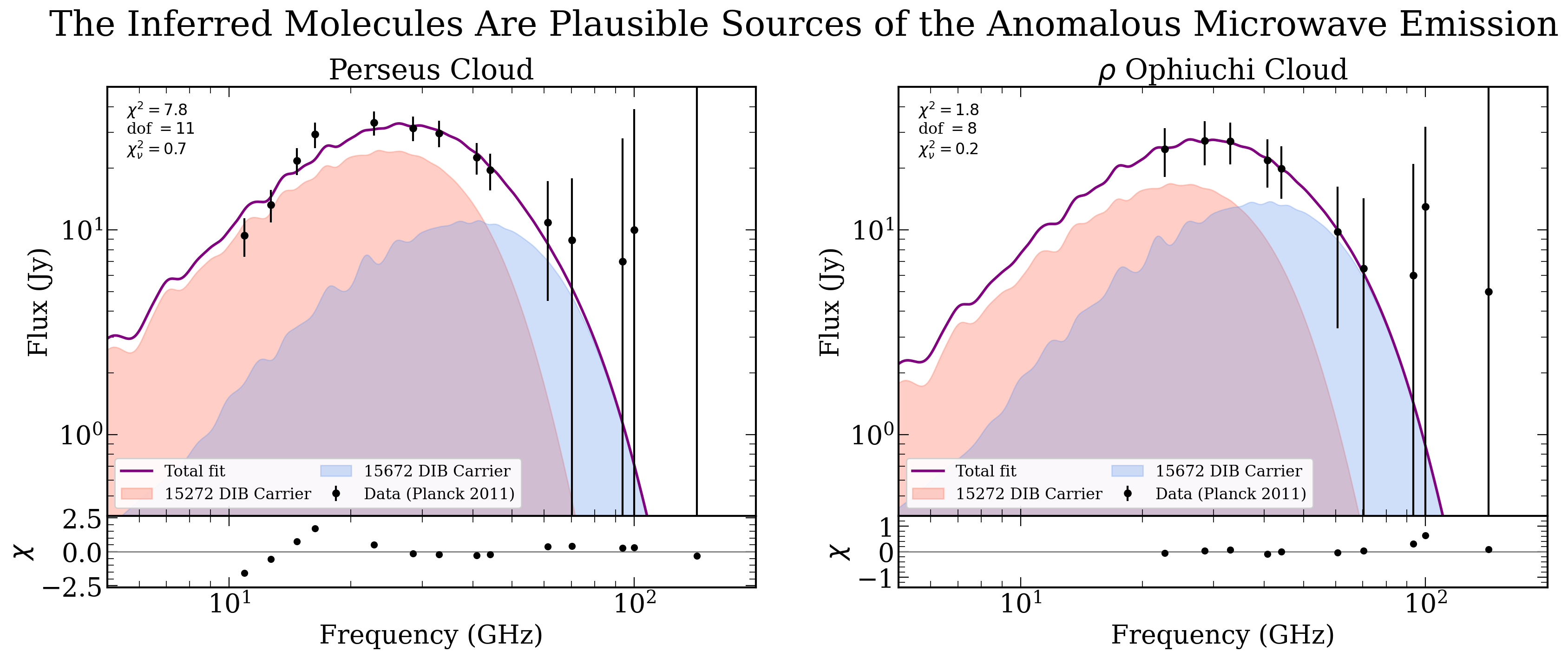}
    \caption{The spectral shape of the Anomalous Microwave Emission (AME) in the Perseus (left) and $\rho$~Ophiuchi (right) Molecular Clouds can be reproduced with $\chi^2_\nu < 1$ by a linear combination of spinning-dust profiles computed directly from the rotational constants and temperatures inferred for our two DIB carriers.  Individual components, smoothed for ease of visualization, correspond to the 15272\,\AA\ (red) and 15672\,\AA\ (blue) carriers; the purple curve is the total model. Data points (black) are component-separated aperture photometry from \cite{PlanckAME2011}. The excellent agreement demonstrates that our molecules are physically consistent with contributing to the AME, although many molecules with similar combinations of rotational constants and temperatures are expected to contribute.}
    \label{fig:AME}
\end{figure*}

The Anomalous Microwave Emission (AME) is a diffuse foreground component peaking at $\nu \sim 20$--$30$\,GHz that was identified in early CMB experiments as an excess over the expected synchrotron, free-free, and thermal-dust contributions \citep{Kogut1996,Leitch1997}. Its spatial correlation with far-infrared emission strongly implicates dust grains as the source, and the most successful physical model models the AME as electric dipole radiation from rapidly spinning ultra-small carbonaceous grains \citep{DraineLazarian1998_spinning,DraineLazarian1998_AME}. Despite decades of modeling, the exact identities of the spinning grains remain unknown. The molecules we have characterized in \S\,\ref{subsec:thermprop}--\ref{subsec:molprop} are precisely the class of object invoked: small, asymmetric carbonaceous rotors. We now investigate whether their \textit{inferred} rotational constants and temperatures yield pure rotational spectra consistent with AME observations.

To calculate the pure rotational spectra of our inferred molecules in the ground state, we can employ \pgopher to simulate $\langle \mathrm{ground} | \mu | \mathrm{ground} \rangle$. We sample our posteriors to produce an average pure rotational spectrum for both the \apDIBa and \apDIBb.

We then fit a non-negative linear combination of the two pure-rotational DIB spectra (using non-negative least squares, NNLS; \citealt{LawsonHanson1974}) to the component-separated aperture-photometry fluxes compiled by \citet{PlanckAME2011} for two canonical AME regions: the Perseus Molecular Cloud and the $\rho$~Ophiuchi Cloud. The Planck fluxes have already been decomposed into spinning-dust, thermal-dust, free-free, synchrotron, and CMB components by \citet{PlanckAME2011}, so the data entering our fit represent the spinning-dust contribution only. We deliberately absorb the absolute normalization\footnote{The normalization depends on a complex combination of the grain number density and electric dipole moments.} into these free amplitudes, since our goal is a test of spectral \textit{shape}, not an inference of grain abundance.

The resulting fits are shown in Figure \ref{fig:AME} and are both quite good with $\chi^2_\nu < 1$ and have no outliers over the relevant AME frequency range. This quality is achieved without any adjustment of the rotational constants or temperatures, both of which are sampled from the posteriors, derived from the entirely independent DIB analysis. For ease of visualization and to reflect our belief that many other similar molecules are likely to contribute to the AME, the curves in Figure \ref{fig:AME} are smoothed with a Gaussian kernel of size $0.0025$ dex.

The central conclusion from Figure~\ref{fig:AME} is one of consistency: the \textit{spectral shape} of the AME in Perseus and $\rho$~Oph is reproduced by a linear superposition of spinning-dust profiles computed from the rotational constants and temperatures of our two DIB carriers. We explicitly do not claim that these two molecules are solely responsible for the AME; the ISM harbors a broad distribution of molecules with different sizes, shapes, and compositions, all of which can contribute profiles of qualitatively similar form \citep{Hensley2017,Dickinson2018}. However, the results, based on the independent DIB analysis, speak to the physical plausibility of our molecules as AME \textit{contributors}.

One limitation of our model is the assumption of a Boltzmann rotational population distribution, which ignores non-equilibrium excitation by UV photons. For small grains, each UV absorption event can transiently drive the grain to super-thermal rotation before it cools.\footnote{Codes such as \texttt{SpDust2} \citep{AliHaimoud2009,Silsbee2011} treat this stochastic process explicitly and would be a natural next step for a more quantitative analysis.} However, given the conservative scope of our claim and the current signal-to-noise of the AME data, this approximation is unlikely to change our conclusion. Other processes may also cause non-Boltzmann distributions, such as collisions with thermal gas atoms or ions, as well as chemical reactions.

\section{Conclusion} \label{sec:conc}

We have presented the first fully Bayesian forward model of the rotational substructure of DIBs that jointly fits the DIB profile and its empirical $R(V)$-derivative, interpreted as a rotational-temperature derivative. Applied to the \apDIBa and \apDIBb, our model yields excellent fits to both observables for both DIBs (all reduced $\chi^2 < 1$), despite their markedly different line shapes. The novel $R(V)$-derivative is essential to the inference, and we show that the DIB profile alone leaves the molecular geometry and therefore number of carbons highly uncertain. When we jointly fit the profile and its $R(V)$-derivative, we break this degeneracy, simultaneously constraining all three rotational constants, the rotational temperature, and their covariances (\S\,\ref{sec:compare_dT}). Furthermore, we are sensitive enough to fit ro-vibronic coupling constants, which encode deformations of the carrier molecule in the excited state.

Our constraints on the full set of molecular parameters show that the carriers of the two DIBs must be distinct molecules.  Both carriers are highly prolate, with axis ratios of $4.6^{+0.6}_{-0.5}$ for the \apDIBa and $7.1^{+1.2}_{-1.1}$ for the \apDIBb. Anchoring our rotational-constant posteriors to known PAHs, we measure $N_{\rm{carbon}} = 24.2^{+2.4}_{-2.0}$ ($290^{+28}_{-24}$~amu) and $N_{\rm{carbon}} = 20.3^{+1.6}_{-1.3}$ ($244^{+19}_{-16}$~amu), respectively. No molecule in either the radio-detected PAH sample or the NASA Ames PAH database is as prolate as the \apDIBb carrier molecule. For the \apDIBa, none of the reference molecules are as prolate and non-planar as our posteriors. Thus, both molecules occupy a part of molecular geometry space largely unexplored by known and candidate PAHs, motivating theoretical exploration of, and direct radio searches for, highly prolate and non-planar ISM molecules. 

We find evidence that both transitions have electronic character. If interpreted as lifetime broadening, the large Lorentzian broadening of the \apDIBa corresponds to a very short upper-state lifetime of $\sim8$~ps, consistent with an electronic transition. The \apDIBb's ro-vibronic coupling requires a $\sim11\%$ ($5\sigma$ from 0) reduction in its upper-state $A$ rotational constant relative to the lower state, far exceeding typical coupling constants measured in purely vibrational transitions in small PAHs, and on the high side even for electronic/vibronic transitions.

Our fits provide a characterization of the thermal environments of the carriers. We find $T_{\rm{rot}} = 6.6^{+1.3}_{-1.1}$~K (\apDIBa) and $8.7^{+1.9}_{-1.6}$~K (\apDIBb), which are consistent with rotational temperatures of radio-detected ISM PAHs. We provide the first measurements of how DIB carrier rotational excitation responds to the dust environment: the rotational temperatures increase by $\mathrm{d}T_{\mathrm{rot}}/\mathrm{d}R(V) = 2.7^{+0.8}_{-0.6}$~K and $2.8^{+0.8}_{-0.5}$~K per unit $R(V)$, for the \apDIBa and \apDIBb respectively. This is accompanied by changes in the DIB strengths, which increase by $28.9^{+1.2}_{-1.3}\%$ and $22.0^{+1.9}_{-1.5}\%$ per unit $R(V)$, respectively. Finally, the pure rotational spectra implied by our posteriors neatly reproduce the spectral shape of AME in the Perseus and $\rho$~Ophiuchi clouds, demonstrating that our carriers are consistent with those proposed to give rise to AME.

Any reasonable change to our modeling setup --- adopting $C_{2v}$ rather than $C_s$ symmetry (Appendix \ref{appsec:alternative_symmetry}), changing the exact fitting region, or further postprocessing of the data (Appendix \ref{appsec:other_fits}) --- leaves all of the main conclusions above unchanged, although some quantities (e.g. $\mathrm{d}T_{\rm rot}/\mathrm{d}R(V)$ for the \apDIBa) shift by $\sim$2$\sigma$. This robustness is only possible due to the unique combination of high S/N DIB profiles and empirical $R(V)$-derivatives of these profiles. We expect such measurements to only grow in number and quality. Ongoing and future spectroscopic surveys will deliver increasingly well-measured profiles and $R(V)$-derivatives for many more of the $>500$ cataloged DIBs, enabling large-scale and efficient characterization of a diverse set of interstellar molecules that probe a large volume of the local interstellar medium -- a scalable complement to direct radio searches. We also expect that continued improvements to the APOGEE pipeline will reduce systematics in the spectra used in this work, and in so doing, improve our measurement. Despite these advances, we caution that the battle against dust is never won \citep{deBeauvoir1949deuxieme}. However, the public release of our code and data opens a new window into constraining the molecular and thermal properties of the DIB carriers for the entire community.

\section{Code and Data Availability} \label{sec:dataavail}

We include a static version of all necessary scripts and data products on Zenodo at \dataset[doi:10.5281/zenodo.25076794]{https://doi.org/10.5281/zenodo.25076794}, \citep{Jespersen2026_DIBZenodo}, which is the recommended source for reproducing our core results. All code and data needed to reproduce our analysis and results are also available at \href{https://github.com/astrockragh/DIB}{https://github.com/astrockragh/DIB}, although we encourage the use of Zenodo for reproducibility as the GitHub repository is under active development and contains all code produced while iterating towards the final result. The \pgopher binaries are likewise included on the \href{https://github.com/astrockragh/DIB}{GitHub}. Further demonstrations and heuristics are available on \href{https://astrockragh.github.io/project/molecule_simulator/}{https://astrockragh.github.io/}. We encourage any reader to either e-mail us directly or open issues on GitHub if any problems arise, or if we can be helpful for future work.

\begin{acknowledgments}
The authors wish to deeply thank Bruce Draine for suggestions which helped shape the direction of our research, as well as helpful comments on the final manuscript which improved its clarity and quality. The authors similarly wish to thank Peter Melchior and Marat Talipov for helpful discussions. C.K.J. acknowledges Marielle Côté-Gendreau's assistance in the formulation and presentation of our work. A.K.S. acknowledges Sophia S\'{a}nchez-Maes for helpful discussions and much support.

C.K.J. acknowledges support from Schmidt Sciences under grant 922, as well as the Eric and Wendy Schmidt AI in Science and Canadian Institute for Theoretical Astrophysics Fellowships. A.K.S. acknowledges that support for this work was provided by NASA through the NASA Hubble Fellowship grant HST-HF2-51564.001-A awarded by the Space Telescope Science Institute, which is operated by the Association of Universities for Research in Astronomy, Inc., for NASA, under contract NAS5-26555.

We acknowledge the support by Center for High-Performance Computing staff Brian Haymore, Anita Orendt, and Martin Cuma at the University of Utah. The authors are also pleased to acknowledge that the work reported on in this paper was substantially performed using the Princeton Research Computing resources at Princeton University which is a consortium of groups led by the Princeton Institute for Computational Science and Engineering (PICSciE) and Office of Information Technology's Research Computing.

Funding for the Sloan Digital Sky Survey V has been provided by the Alfred P. Sloan Foundation, the Heising-Simons Foundation, the National Science Foundation, and the Participating Institutions. SDSS acknowledges support and resources from the Center for High-Performance Computing at the University of Utah. SDSS telescopes are located at Apache Point Observatory, funded by the Astrophysical Research Consortium and operated by New Mexico State University, and at Las Campanas Observatory, operated by the Carnegie Institution for Science. The SDSS web site is \url{www.sdss.org}.

SDSS is managed by the Astrophysical Research Consortium for the Participating Institutions of the SDSS Collaboration, including the Carnegie Institution for Science, Chilean National Time Allocation Committee (CNTAC) ratified researchers, Caltech, the Gotham Participation Group, Harvard University, Heidelberg University, The Flatiron Institute, The Johns Hopkins University, L'Ecole polytechnique f\'{e}d\'{e}rale de Lausanne (EPFL), Leibniz-Institut f\"{u}r Astrophysik Potsdam (AIP), Max-Planck-Institut f\"{u}r Astronomie (MPIA Heidelberg), Max-Planck-Institut f\"{u}r Extraterrestrische Physik (MPE), Nanjing University, National Astronomical Observatories of China (NAOC), New Mexico State University, The Ohio State University, Pennsylvania State University, Smithsonian Astrophysical Observatory, Space Telescope Science Institute (STScI), the Stellar Astrophysics Participation Group, Universidad Nacional Aut\'{o}noma de M\'{e}xico, University of Arizona, University of Colorado Boulder, University of Illinois at Urbana-Champaign, University of Toronto, University of Utah, University of Virginia, Yale University, and Yunnan University.

\end{acknowledgments}

\begin{contribution}

Here we use the \href{https://credit.niso.org/}{Contributor Roles Taxonomy (CRediT)} system to list the roles and contributions of the authors.
\textbf{Conceptualization}: CKJ, AKS, \textbf{Data curation}: AKS, \textbf{Investigation}: CKJ, AKS, \textbf{Methodology}: CKJ, AKS, \textbf{Resources}: CKJ, AKS, \textbf{Software}: CKJ, AKS, \textbf{Validation}: CKJ, AKS, \textbf{Visualization}: CKJ, \textbf{Writing – original draft}: CKJ, AKS, \textbf{Writing – review \& editing}: CKJ, AKS.

\end{contribution}

\facilities{Sloan (APOGEE), Du Pont (APOGEE), Gaia}

\software{Matplotlib \citep{matplotlib}, pandas \citep{pandas}, jupyter \citep{jupyter}, numpy \citep{numpy}, Julia \citep{bezanson2017julia}, FITSIO.jl \citep{Pence_2010_A_A}, HDF5.jl \citep{hdf5}, \pgopher \citep{Western2017_pgopher}, \texttt{emcee} \citep{emcee}}

The authors acknowledge the use of Claude Opus (5.5) and Fable 5.1/5.2 (Anthropic) for editing the final text, for optimizing code performance, and for standardizing the public Zenodo repository.

\bibliography{RvDIBs}{}
\bibliographystyle{aasjournalv7}
\clearpage
\appendix

\section{Alternative Symmetry Assumptions}\label{appsec:alternative_symmetry}

We adopt an assumed $C_s$ symmetry throughout the main text guided by the principle that ``Everything should be made as simple as possible, but not simpler.''\footnote{Often erroneously attributed to Einstein, who actually did say the much more lyrical ``It can scarcely be denied that the supreme goal of all theory is to make the irreducible basic elements as simple and as few as possible without having to surrender the adequate representation of a single datum of experience.''} However, we discuss other symmetry groups choices below.

\subsection{Linear Rigid Rotor $C_{\infty v}$} \label{appsubsec:modelRigidRot}

A rigid rotor is the simplest model of rotational spectra, where only temperature, one transition dipole axis, one rotational constant (often called B, but effectively comparable to our C's), and one ro-vibronic coupling are relevant. These models have historically been fit to the DIB profiles in the IR, where the shape is so broad that only one rotational constant can be strongly constrained (as is shown in Figure \ref{fig:direct_dT_compare}). Doing so gives $T \sim 11$K and $B\sim 120$ MHz for the \apDIBa ($T \sim 11$K and $B\sim 50$ MHz for the \apDIBb), but the linear rotor model does not result in satisfying fits for the combination of the direct profile and the $R(V)$-derivative for the \apDIBa and \apDIBb. We show fits assuming linear symmetry in Figure \ref{fig:linear_both}, and report goodness of fit and model comparison metrics in Appendix \ref{appsec:AIC_BIC}. In Figure \ref{fig:linear_both}, we also see that the model misspecification manifests itself as extremely small uncertainties on the derived parameters.

\begin{figure*}
    \centering                               
    \includegraphics[width=0.8\linewidth, trim={0cm 0cm 0cm 0cm}, clip]{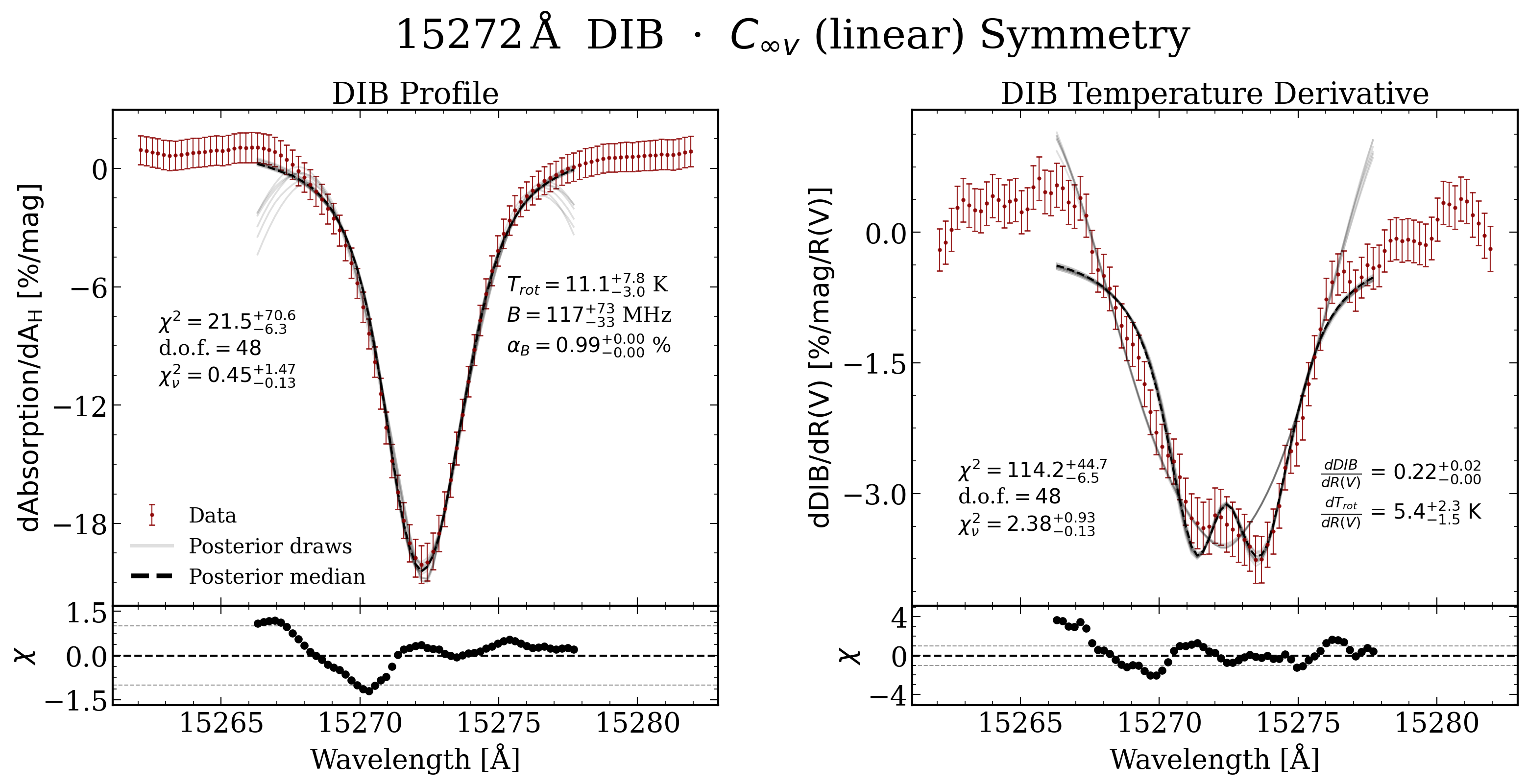}
    \includegraphics[width=0.8\linewidth, trim={0cm 0cm 0cm 0cm}, clip]{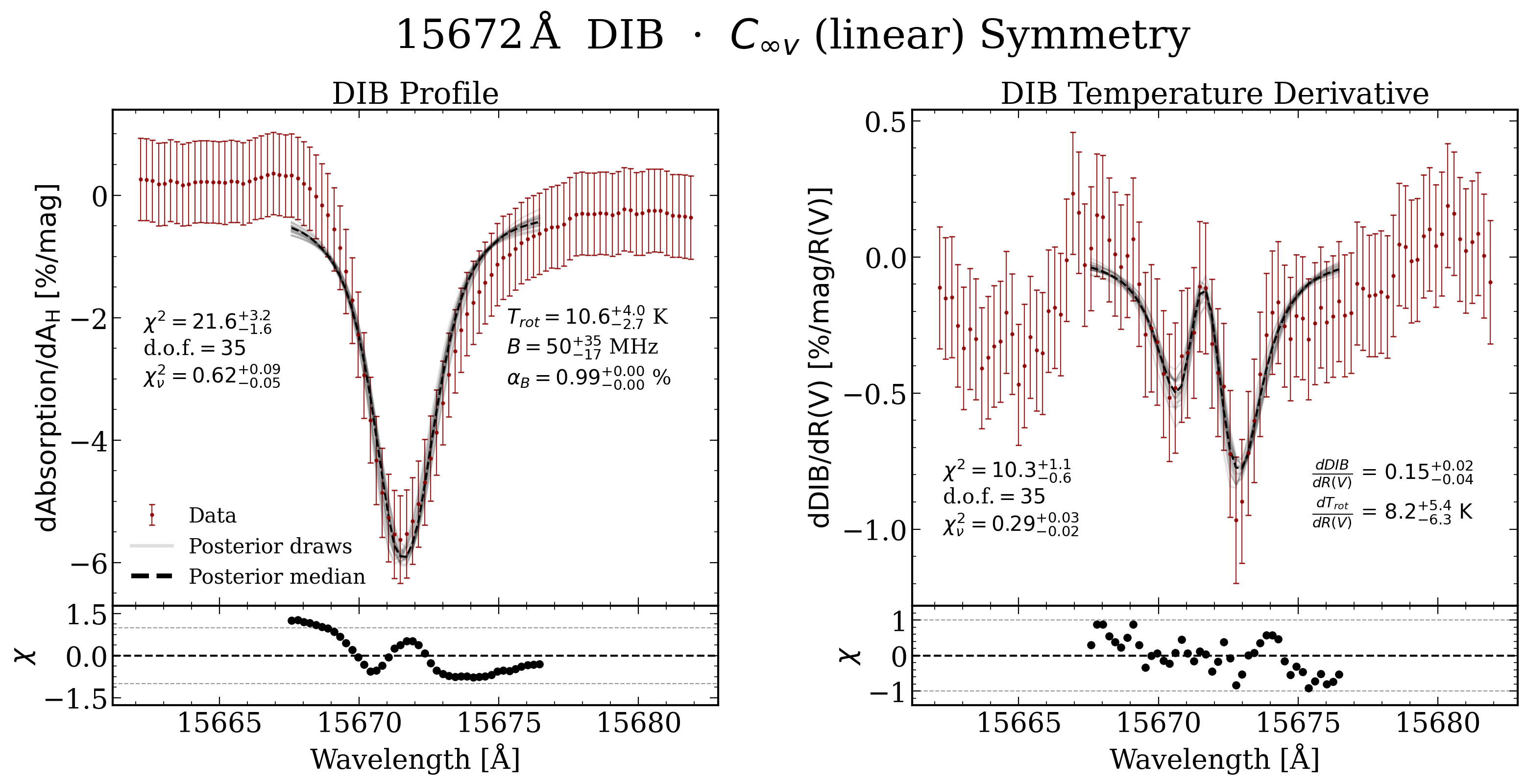}
    \caption{Model fits for the \apDIBvala and \apDIBvalb DIBs assuming linear symmetry. Since the model has such difficulty capturing the main features of the profiles and $R(V)$-derivatives, especially for the \apDIBa, the posterior splits into a bimodal posterior.}
    \label{fig:linear_both}
\end{figure*}

\subsection{Asymmetric Top $C_{2v}$} \label{appsubsec:modelC2v}

Dropping $C_\infty$ symmetry, we arrive at $C_{n v}$ for finite $n$, where we will consider the smallest $n$ of 2. A molecule with this symmetry has only one axis with nonzero transition dipole moment.

This leads us to a set of equations (similar to Equations \ref{eq:modelCs}) that can be used to relate simulated theoretical profiles to our data. We once again have the measurement of the DIB profile $\frac{\partial f(\lambda)}{\partial E}$, and the derivative of the profile with respect to $R(V)$, $\frac{\partial f (\lambda)} {\partial R(V)}$, which we again postulate to be related to a linear combination of our \pgopher-simulated theoretical profile $p(\lambda)$ and its temperature derivative $\frac{\partial p(\lambda)}{\partial T}$ in the following equation system

\begin{ceqn}
\begin{align} \label{eq:modelC2v}
 \frac{\partial f (\lambda)}{\partial E} &= d + \gamma p(\lambda) \\\nonumber
 \frac{\partial f (\lambda)}{\partial R(V)} &= e + \alpha p(\lambda) + \beta \frac{\partial p(\lambda)}{\partial T}
\end{align}
\end{ceqn}

\noindent similar to Equations \ref{eq:modelCs}, but since $C_{2v}$ admits only one dipole moment, without the ratio between the two spectra resulting from excitation via the two different $C_s$ dipole moments. In the high symmetry limit, where $C_{s}$ reduces to $C_{2v}$, one of the dipole moments is forced to zero ($\mu_b \rightarrow 0$) by symmetry, or in the notation used in the main text, ($\mu_b/\mu_a \rightarrow 0$). The first equation simply consists of a scaling constant, $\gamma$, relating the amplitudes of the theoretical and measured profiles to one another, and a constant background offset level, $d$. The second equation includes a different constant background offset level, $e$, as well as a linear combination of the DIB profile, scaled by a different scaling constant, $\alpha$, and the DIB profile's temperature derivative, scaled by $\beta$. As discussed in the main text, this model for the $\frac{\partial f (\lambda)}{\partial R(V)}$ thus physically combines an overall change in amplitude with a change in temperature. As shown in the main text, all constants but the background offsets $d$ and $e$ are physically meaningful and interpretable.

\begin{figure*}
    \centering                               
    \includegraphics[width=0.95\linewidth, trim={0cm 0cm 0cm 0cm}, clip]{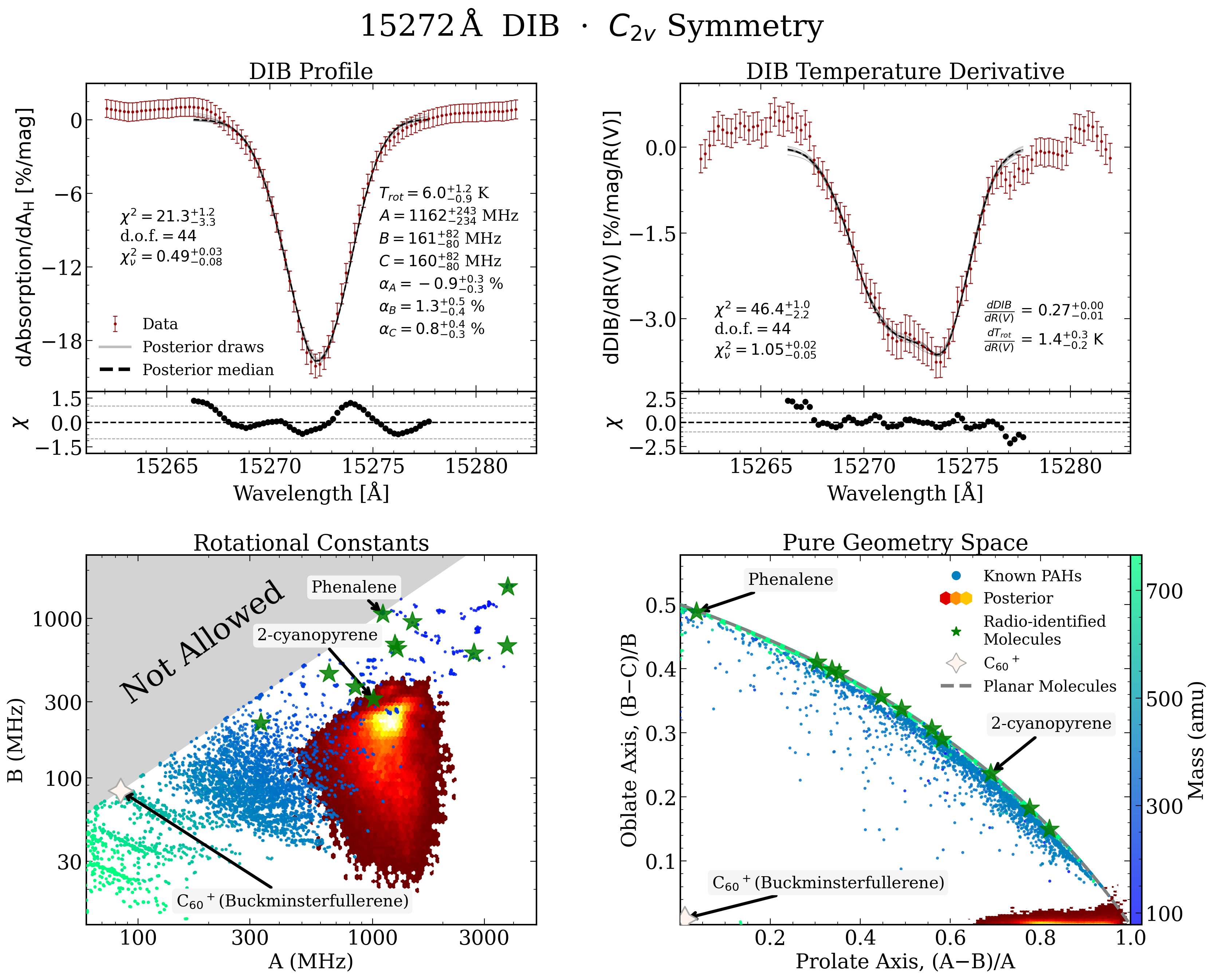}
    \caption{Same as Figure \ref{fig:AB_chemistry_15272}, but assuming $C_{2v}$ symmetry. As $C_{2v}$ is a subset of $C_{s}$, the fits are significantly worse, but all posterior quantities are fully consistent with the posterior resulting from adopting $C_s$-symmetry.}
    \label{fig:AB_chemistry_15272_c2v}
\end{figure*}

\begin{figure*}
    \centering                               
    \includegraphics[width=0.95\linewidth, trim={0cm 0cm 0cm 0cm}, clip]{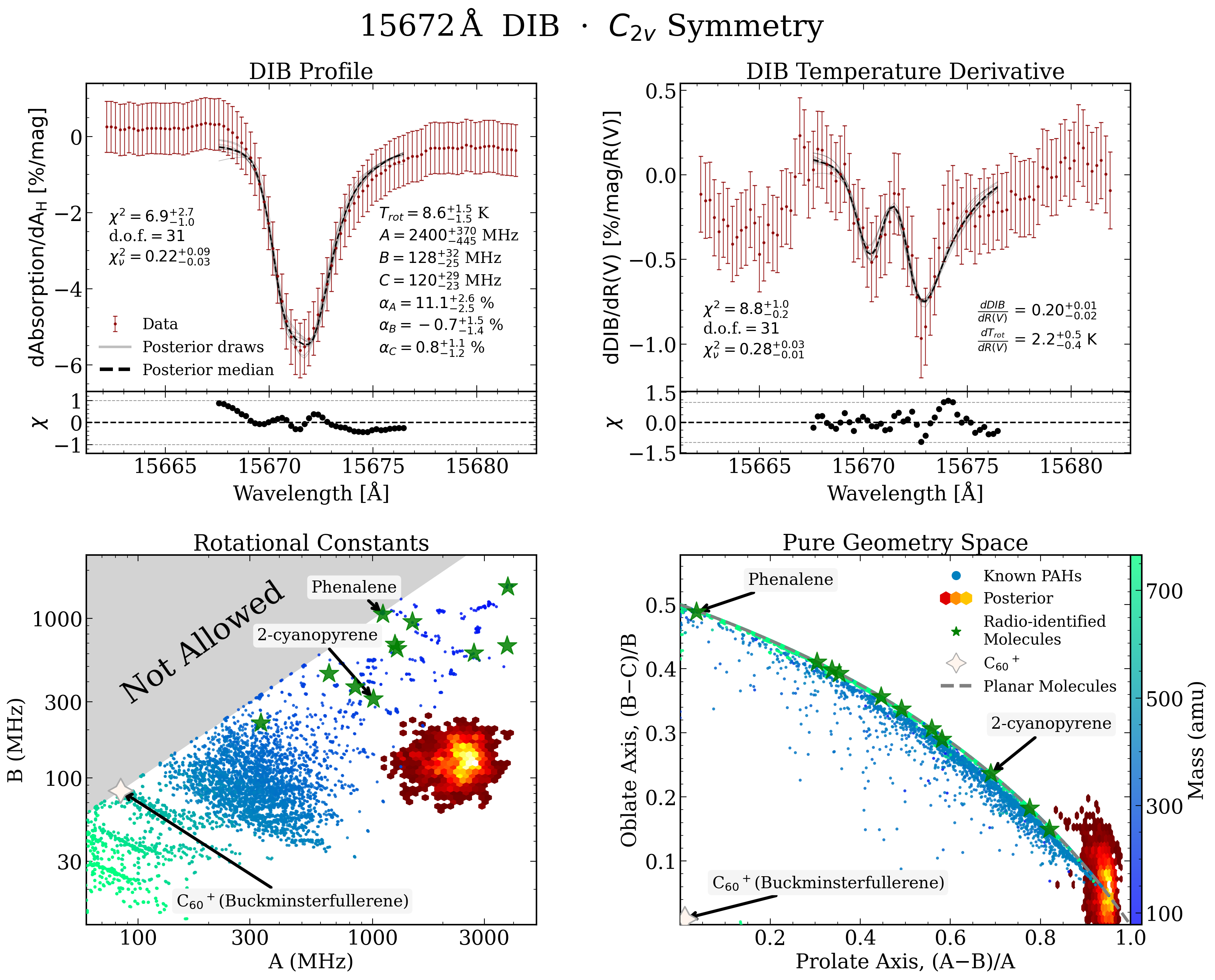}
    \caption{Same as Figure \ref{fig:AB_chemistry_15672}, but assuming $C_{2v}$ symmetry. As $C_{2v}$ is a subset of $C_{s}$, the fits are slightly worse, but the difference is not as remarkable as for the \apDIBa. This reflects that the dipole ratios when assuming $C_s$ symmetry are already marginally consistent with $C_{2v}$ symmetry. However, all posterior quantities are fully consistent with the posterior resulting from adopting $C_s$-symmetry.}
    \label{fig:AB_chemistry_15672_c2v}
\end{figure*}

Fitting assuming $C_{2v}$ symmetry results in worse fits than assuming $C_s$ symmetry, especially for the \apDIBa, as can be seen by comparing either Table \ref{tab:results_Cs} and Table \ref{tab:results_C2v}, or by comparing Figures \ref{fig:AB_chemistry_15272} and \ref{fig:AB_chemistry_15672} with Figures \ref{fig:AB_chemistry_15272_c2v} and \ref{fig:AB_chemistry_15672_c2v}. Even though $C_s$-symmetry requires adding one extra parameter (the ratio between the strengths of the two dipole moments, relative to just one for $C_{2v}$), this is strongly statistically justified for the \apDIBa (as per Wilk's Theorem \citep{Wilks1938}), and marginally justified for the \apDIBb. This is explored further in Appendix \ref{appsec:AIC_BIC}. For the \apDIBa, the difference between $C_s$ and $C_{2v}$ is more significant, reflecting that the $C_s$-inferred $\mu_b/\mu_a$ for this DIB is completely inconsistent ($>5\sigma$) with $\mu_b/\mu_a \approx 0$, as measured from the samples. For the \apDIBb, the difference is much smaller, reflecting that the $C_s$-inferred $\mu_b/\mu_a$ for this DIB is marginally consistent ($\approx2\sigma$) with $\mu_b/\mu_a \approx 0$.

Despite these differences, the results that we obtain from fitting our data assuming $C_{2v}$ (presented in Table \ref{tab:results_C2v}) are broadly consistent with the results presented in the main text, although the posterior volumes (and sometimes shapes) change considerably. Thus, the main conclusions presented in the text are robust to the choice of symmetry group between $C_{2v}$ and $C_s$, although the confidence intervals from $C_{2v}$ are less credible due to the evident model misspecification that results from assuming $C_{2v}$ for the \apDIBa. However, the fact that our results remain stable despite the changing assumptions and light model misspecification lends confidence in our results. 

\begin{table*}
    \centering
    \caption{Marginal posteriors for physical parameters from fitting our ro-vibronic model to the \apDIBa and \apDIBb assuming $C_{2v}$ symmetry. For ease of comparison, the corresponding $C_s$ values from Table~\ref{tab:results_Cs} are repeated as reference values in \textcolor{gray}{\textit{grey italics}}. In $C_{2v}$, $\mu_b/\mu_a$ vanishes by definition.}
    \begin{tabular}{l@{\hspace{12pt}}c@{\hspace{10pt}}c@{\hspace{28pt}}c@{\hspace{10pt}}c}
        \hline\hline
        & \multicolumn{2}{c}{\apDIBa} & \multicolumn{2}{c}{\apDIBb} \\
        Properties & $C_{2v}$ & \refval{C_s} & $C_{2v}$ & \refval{C_s} \\
        \hline
        \multicolumn{5}{c}{\textbf{Rotational}} \\
        $A~[\mathrm{MHz}]$ & $1162^{+243}_{-234}$ & \refval{1024^{+236}_{-189}} & $2400^{+370}_{-444}$ & \refval{2300^{+388}_{-412}} \\
        $B~[\mathrm{MHz}]$ & $161^{+82}_{-80}$ & \refval{93^{+31}_{-26}} & $128^{+32}_{-25}$ & \refval{90^{+28}_{-25}} \\
        $C~[\mathrm{MHz}]$ & $160^{+82}_{-80}$ & \refval{89^{+32}_{-26}} & $120^{+29}_{-23}$ & \refval{86^{+26}_{-23}} \\
        $100 (1 -\frac{A_{\rm{upper}}}{A_{\rm{lower}}})$~[\%] & $-0.92^{+0.30}_{-0.34}$ & \refval{-0.52^{+0.39}_{-0.39}} & $11.08^{+2.55}_{-2.49}$ & \refval{11.20^{+2.30}_{-2.05}} \\
        $100 (1 -\frac{B_{\rm{upper}}}{B_{\rm{lower}}})$~[\%] & $1.28^{+0.46}_{-0.36}$ & \refval{1.01^{+0.62}_{-0.61}} & $-0.65^{+1.49}_{-1.43}$ & \refval{0.07^{+1.36}_{-1.58}} \\
        $100 (1 -\frac{C_{\rm{upper}}}{C_{\rm{lower}}})$~[\%] & $0.81^{+0.40}_{-0.35}$ & \refval{0.89^{+0.61}_{-0.57}} & $0.82^{+1.12}_{-1.16}$ & \refval{0.60^{+1.27}_{-1.10}} \\
        $\mu_b/\mu_a$ & $\equiv 0$ & \refval{3.7^{+2.0}_{-1.2}} & $\equiv 0$ & \refval{0.41^{+0.20}_{-0.16}} \\
        [6pt]
        \hline
        \multicolumn{5}{c}{\textbf{Thermal}} \\[2pt]
        $T_{\mathrm{rot}}~[K]$ & $6.0^{+1.2}_{-0.9}$ & \refval{6.6^{+1.3}_{-1.1}} & $8.6^{+1.6}_{-1.5}$ & \refval{8.7^{+1.9}_{-1.6}} \\
        $\mathrm{d}T_{\mathrm{rot}}/\mathrm{d}R(V)~[K]$ & $1.4^{+0.3}_{-0.2}$ & \refval{2.7^{+0.8}_{-0.6}} & $2.2^{+0.5}_{-0.4}$ & \refval{2.8^{+0.8}_{-0.5}} \\
        [6pt]
        \hline
        \multicolumn{5}{c}{\textbf{Miscellaneous}} \\[2pt]
        $\mathrm{d(DIB)/d}R(V)$~[\%] & $27.4^{+0.3}_{-0.5}$ & \refval{28.9^{+1.2}_{-1.3}} & $20.3^{+1.5}_{-1.5}$ & \refval{22.0^{+1.9}_{-1.5}} \\
        $\tau_\mathrm{Lorentz}$ [Å] & $0.55^{+0.55}_{-0.14}$ & \refval{1.53^{+0.27}_{-0.34}} & $0.16^{+0.14}_{-0.10}$ & \refval{0.16^{+0.15}_{-0.10}} \\
        [6pt]
        \hline
        \multicolumn{5}{c}{\textbf{Goodness of Fit}} \\[2pt]
        $\chi^2$ (reduced) & $21.3^{+1.2}_{-3.3}$ \rchi{0.49^{+0.03}_{-0.08}} & \refval{6.1^{+0.9}_{-1.4}} \refrchi{0.14^{+0.02}_{-0.03}} & $6.9^{+2.7}_{-1.0}$ \rchi{0.22^{+0.09}_{-0.03}} & \refval{6.7^{+2.3}_{-2.1}} \refrchi{0.22^{+0.08}_{-0.07}} \\[4pt]
        $\chi^2_\mathrm{dT}$ (reduced) & $46.4^{+1.0}_{-2.2}$ \rchi{1.05^{+0.02}_{-0.05}} & \refval{33.9^{+2.9}_{-5.1}} \refrchi{0.79^{+0.07}_{-0.12}} & $8.8^{+1.0}_{-0.2}$ \rchi{0.28^{+0.03}_{-0.01}} & \refval{7.9^{+0.8}_{-0.7}} \refrchi{0.26^{+0.03}_{-0.02}} \\[4pt]
        $\chi^2_\mathrm{total}$ (reduced) & $67.6^{+1.7}_{-4.0}$ \rchi{0.77^{+0.04}_{-0.09}} & \refval{40.8^{+3.2}_{-5.3}} \refrchi{0.44^{+0.04}_{-0.08}} & $15.7^{+2.9}_{-1.2}$ \rchi{0.25^{+0.04}_{-0.02}} & \refval{14.5^{+2.6}_{-2.3}} \refrchi{0.23^{+0.04}_{-0.03}} \\
        [6pt]
        \hline
    \end{tabular}
    \label{tab:results_C2v}
\end{table*}

\subsection{Centrosymmetric groups}

For the present analysis we restrict the carrier symmetry to the non-centrosymmetric point groups $C_{\infty v}$, $C_{2v}$, and $C_s$, and do not consider the centrosymmetric groups (e.g.,\ $D_{\infty h}$, $D_{2h}$). This choice is not a statement about transition allowedness: because we attribute the band to a ro-vibrational (or, as we argue is more likely, ro-vibronic) transition, the transition moment can be supplied by the vibrational/electronic motion rather than by a permanent dipole, so a centrosymmetric carrier could in principle produce a comparable band envelope.

\section{Fitting other combinations of our data: The PCA temperature derivative}
\label{appsec:other_fits}

\begin{figure}
    \centering
    \hspace{-20pt}
    \includegraphics[width=1.05\linewidth, trim={0cm 0.25cm 0cm 1cm}, clip]{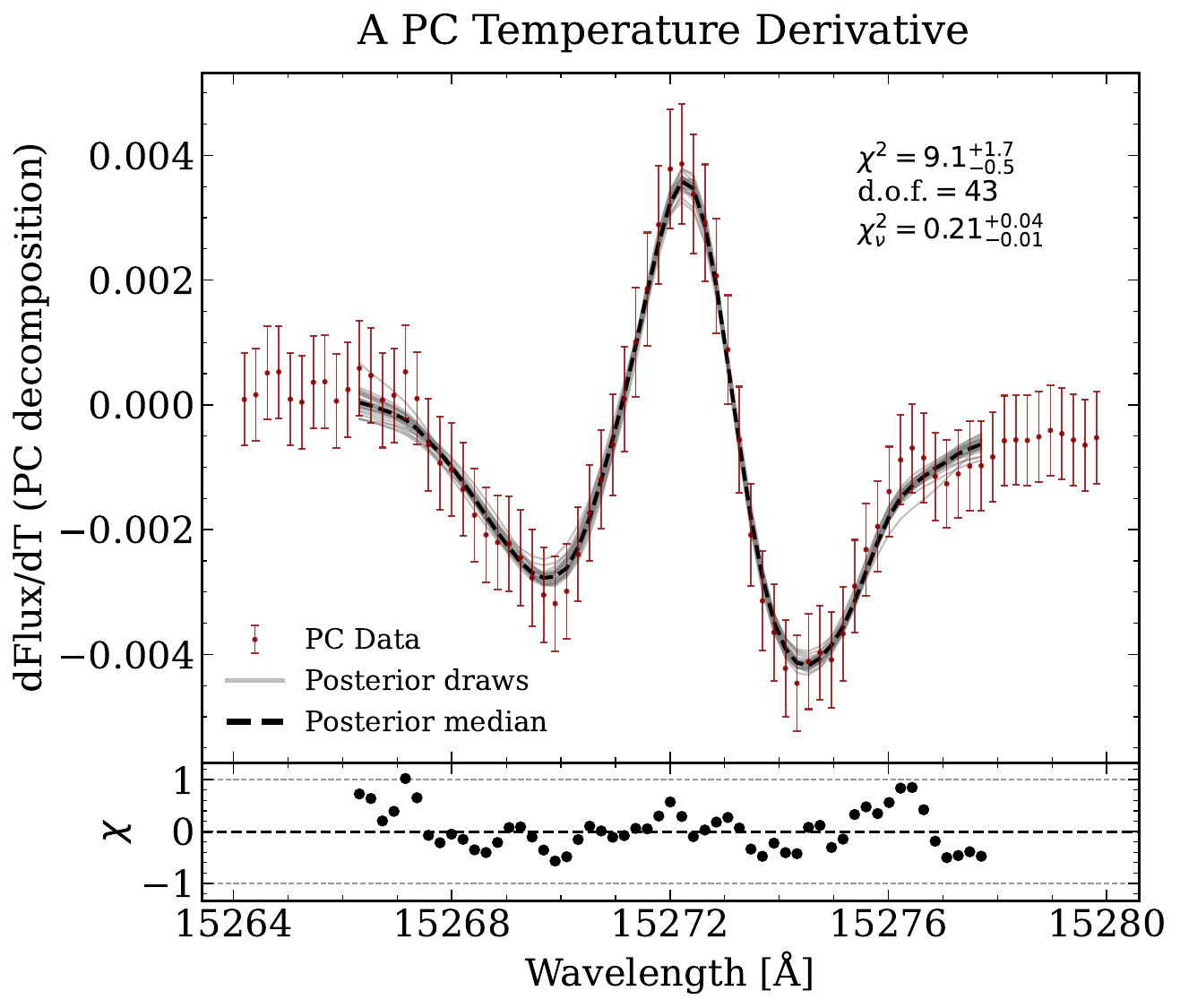}
    \caption{An excellent fit to a Principal Component decomposition of the $R(V)$-derivative is achieved using the same model and parameters inferred from the fiducial fit. The thermal rotational substructure variation is very clear in the PC space, as is our model's ability to fit it. This further raises confidence in our interpretation of the $R(V)$-derivative as a temperature variation.}
    \label{fig:pca_only_plot}
\end{figure}

Our combined data opens up a window into the sources of potential biases when either fitting only subsets of our data, or adopting different ways of further processing our data. A specific question of interest is to what extent our interpretation of the $R(V)$-derivative as a temperature is correct. As a way of further validating our results, we thus attempt to further isolate the temperature variation by making a Principal Component (PC) decomposition of the $R(V)$-derivative over the other variation profiles presented by \cite{SaydjariGreen2026_DIBs_ApJ}. This effectively means linearly projecting out the main DIB profile from the $R(V)$-derivative, mimicking the linear model defined in Equation \ref{eq:modelCs}. This makes the thermal rotational substructure variation very clear. The effectiveness of this process can be verified by then reconstructing the temperature variation profile from the PCs, which works excellently for the \apDIBa, and a little less well for the \apDIBb. For the \apDIBa, we can proceed with fitting our model with the PC-decomposed temperature variation profile. The results are shown in Figure \ref{fig:pca_only_plot}, where we model the PC temperature variation profile using the molecular/thermal parameters inferred from the fiducial \apDIBvala model, but refit all relevant scalars. The excellent fit, despite these data not being directly used in the fitting procedure, is striking, and shows that the PC decomposition gives the same results despite having to refit all scalars. When fitting using the PC thermal profile, the inferred molecular and thermal parameters are all less than $2\sigma$ away from those inferred from the fiducial model fit. This further raises our belief in our interpretation of the $R(V)$-derivative as a temperature derivative.

We have furthermore verified that results are robust to changing the exact region of fitting by $\pm 10$ data points on either side of the DIB, although the constraining power of course drops significantly when decreasing the fitting range, and some parameters controlling the wings of our profiles, like the Lorentzian broadening and to a lesser extent the ro-vibrational couplings, have posteriors essentially equal to the prior. However, we do not fully trust the backgrounds outside the fitted region.

\section{Full Posterior Plots}
\label{appsec:cornerplots}

In Table \ref{tab:results_Cs} we provide the results as marginalized posteriors for each parameter, and partial posterior plots in Figures \ref{fig:AB_chemistry_15272}-\ref{fig:AB_chemistry_15672}, as well as Figure \ref{fig:direct_dT_compare}. The full posteriors are also of significant interest, for identifying degeneracies/couplings between parameters, as well as showing the actual posterior volume.

\begin{figure*}
    \centering                               
    \includegraphics[width=0.9\linewidth, trim={0cm 0cm 0cm 1cm}, clip]{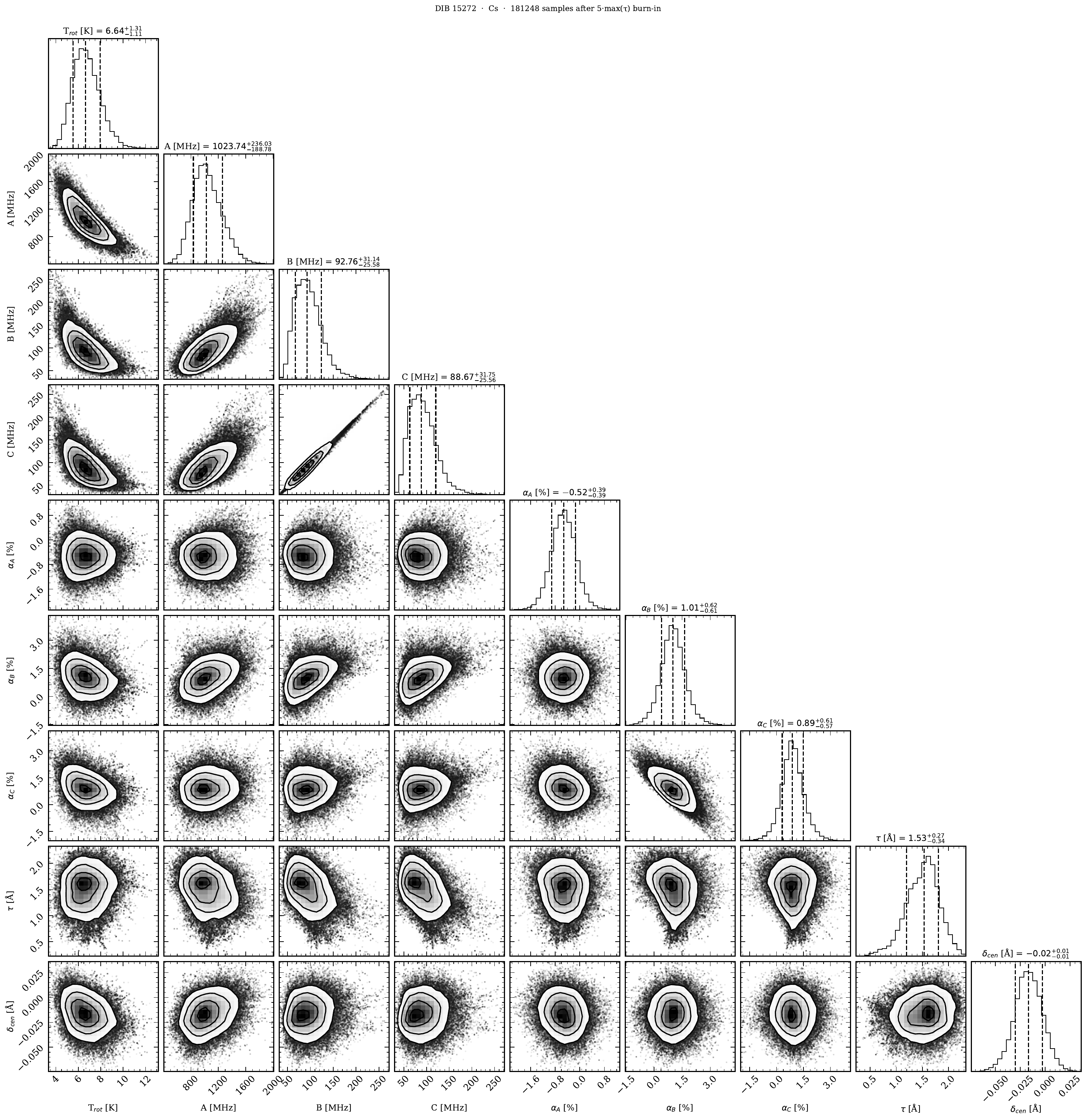}
    \caption{A corner plot covering all \pgopher parameters for the fiducial run for the \apDIBa.}
    \label{fig:corner_15272}
\end{figure*}

\begin{figure*}
    \centering                               
    \includegraphics[width=0.9\linewidth, trim={0cm 0cm 0cm 1cm}, clip]{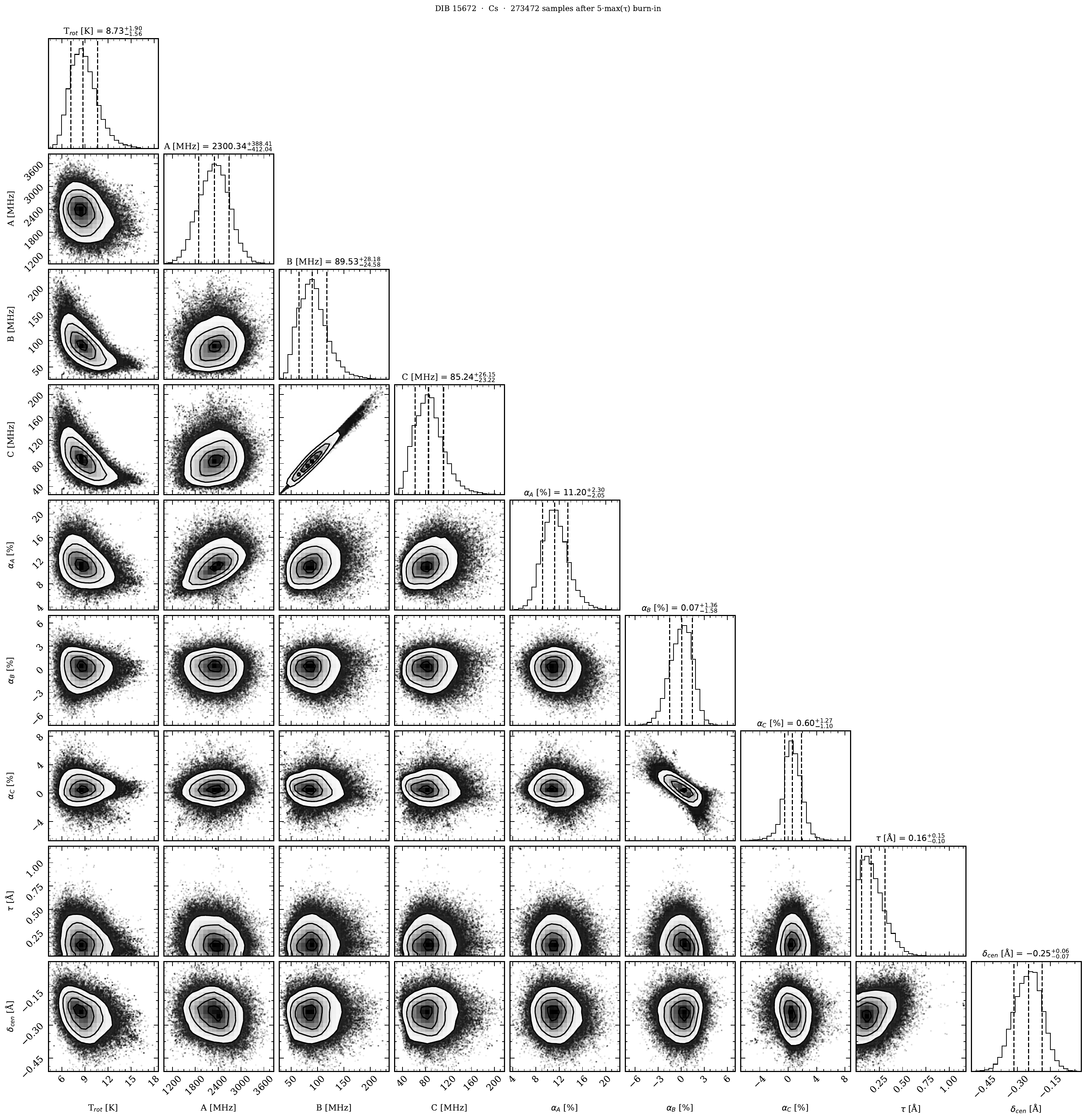}
    \caption{A corner plot covering all \pgopher parameters for the fiducial run for the \apDIBb.}
    \label{fig:corner_15672}
\end{figure*}

\begin{figure*}
    \centering                               
    \includegraphics[width=0.49\linewidth, trim={0cm 0cm 0cm 1cm}, clip]{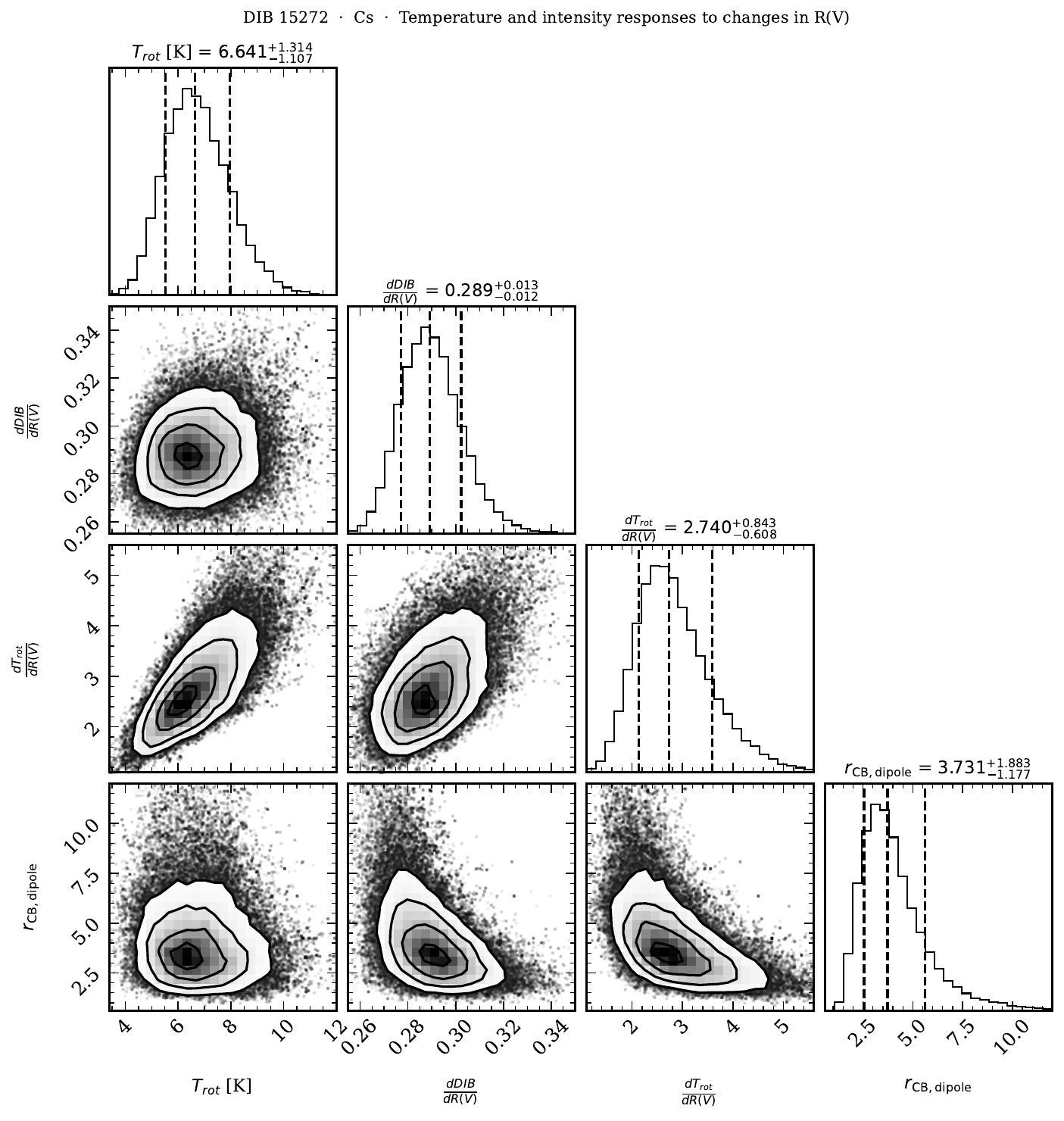}
    \hfill
    \includegraphics[width=0.49\linewidth, trim={0cm 0cm 0cm 1cm}, clip]{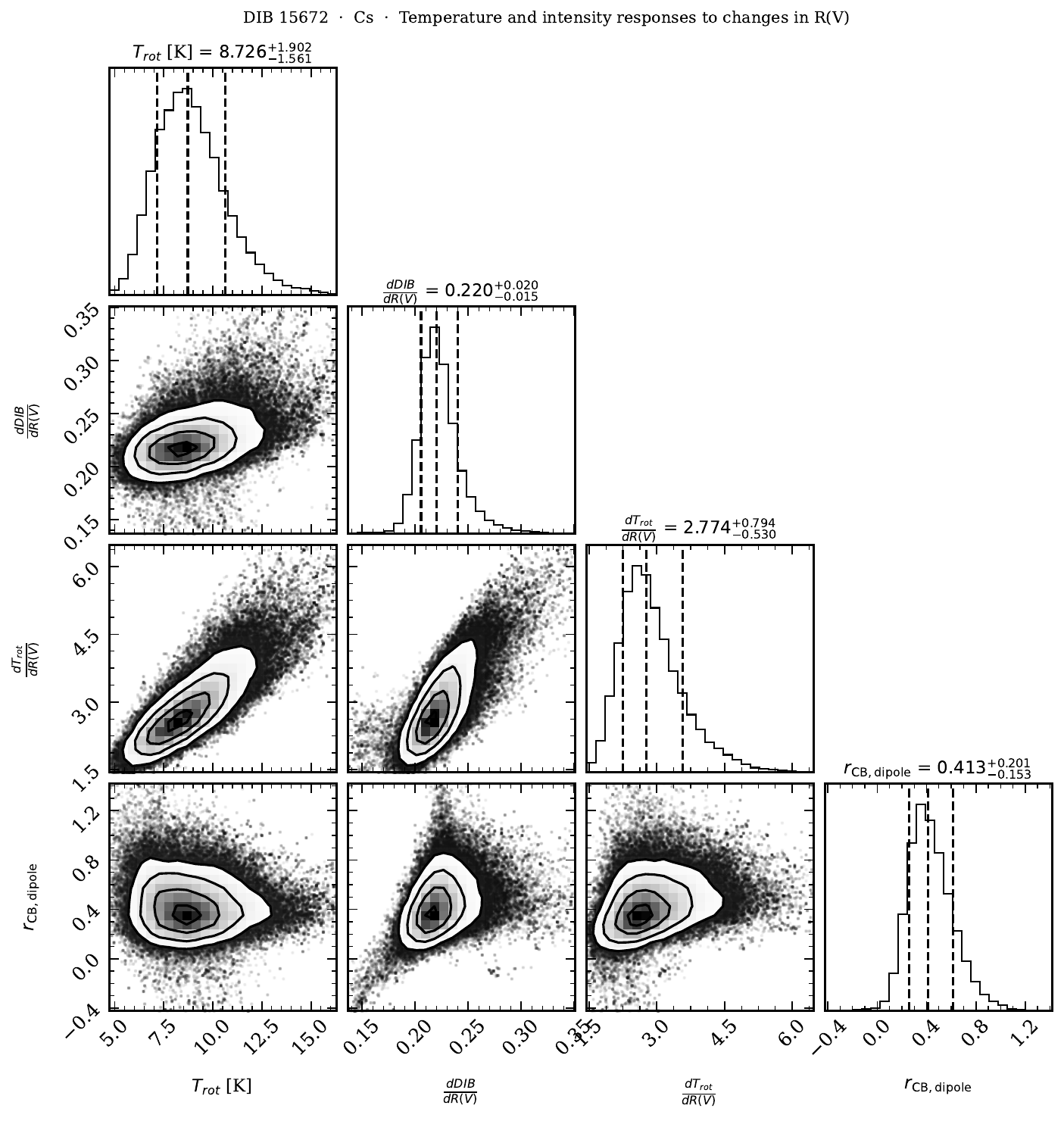}
    \caption{Corner plots showing the posteriors for the $R(V)$-variation measurements that can be derived from the fitted scalars, as well as the fitted ratio of the two $C_s$-allowed spectra. Results are shown for the fiducial runs for the \apDIBa (left) and \apDIBb (right).}
    \label{fig:corner_both}
\end{figure*}

In Figures \ref{fig:corner_15272} and \ref{fig:corner_15672} we show the full posterior of the 9-parameter \pgopher forward model for the \apDIBa and \apDIBb. Corner plots containing the transformed versions of scalar coefficients in the fit in terms of physical quantities, such as $R(V)$-variation in DIB properties and the dipole moment ratio between the two rotational axes, are shown along with the rotational temperature in Figure \ref{fig:corner_both}.

For the molecular and thermal parameters, we observe the degeneracy between the rotational constants $A, B, C$, and the rotational temperature we discussed above. Furthermore, we observe that $B$ and $C$ are highly correlated for both DIBs. There are also some correlations between the $B$ and $C$ ro-vibrational coupling constants, but to a lesser extent.

For the derived parameters, we observe a strong, almost linear, correlation between $T_\mathrm{rot}$ and $\frac{dT_\mathrm{rot}}{dR(V)}$. This implies that the constraint on $\frac{dT_\mathrm{rot}}{dR(V)}$ is closer to fundamentally being a constraint on the \textit{fractional} variation, i.e. $\frac{dT_\mathrm{rot}}{dR(V)} / T_\mathrm{rot}$.

\section{The inertial defect prior}
\label{appsec:inertial_defect_prior}

\begin{figure}
    \centering
    \includegraphics[width=0.9\linewidth]{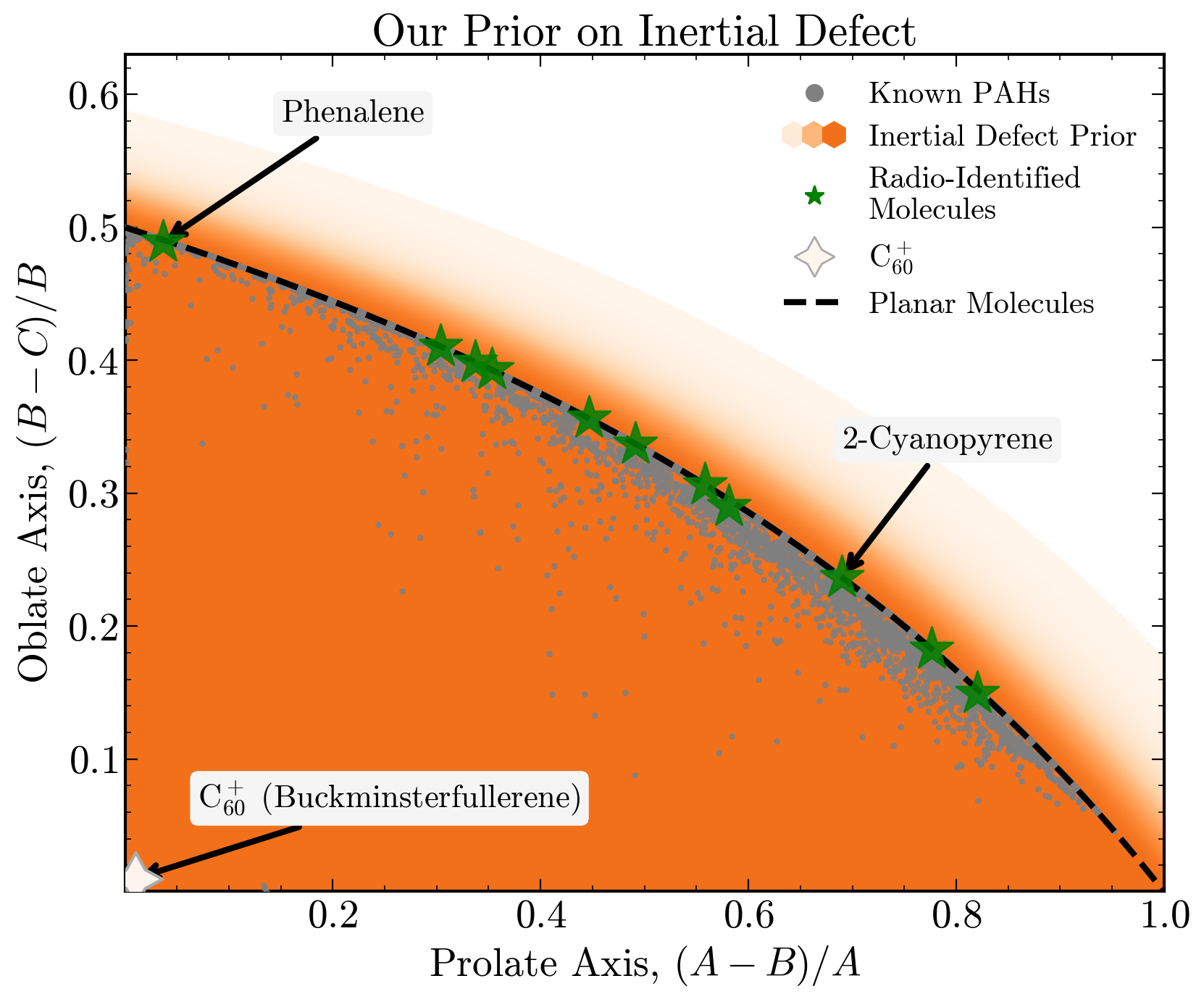}
    \caption{A visualization of the inertial defect prior that we impose, with a constant level for all defects interior to the planar molecule line and a shallow Gaussian drop off on the typically disallowed side of the planar line.}
    \label{fig:inertial_defect_prior}
\end{figure}

\begin{figure*}
    \centering                               
    \includegraphics[width=0.485\linewidth, trim={0cm 0cm 0cm 0cm}, clip]{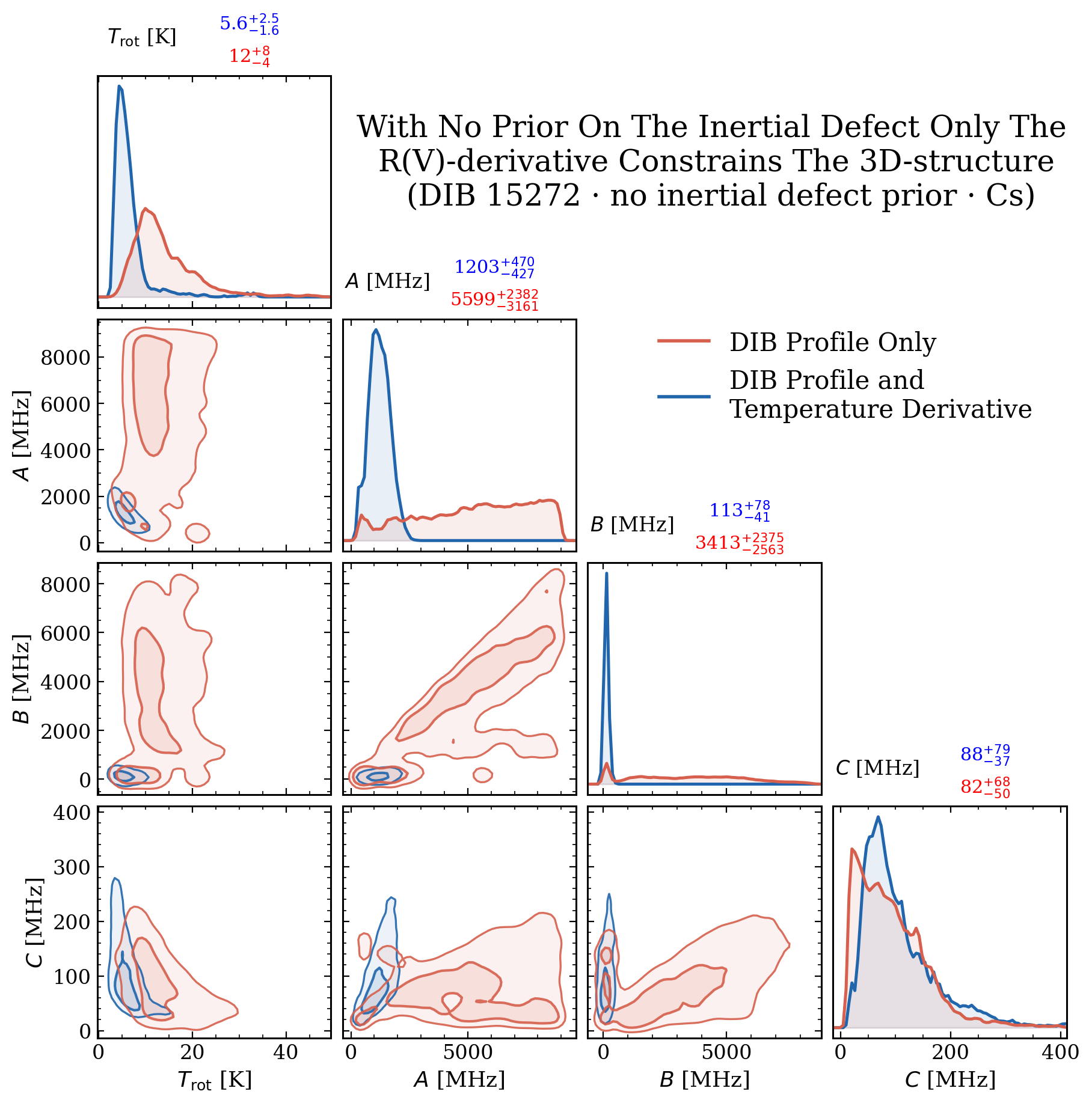}
    \hfill
    \includegraphics[width=0.505\linewidth, trim={0cm 0cm 0cm 0cm}, clip]{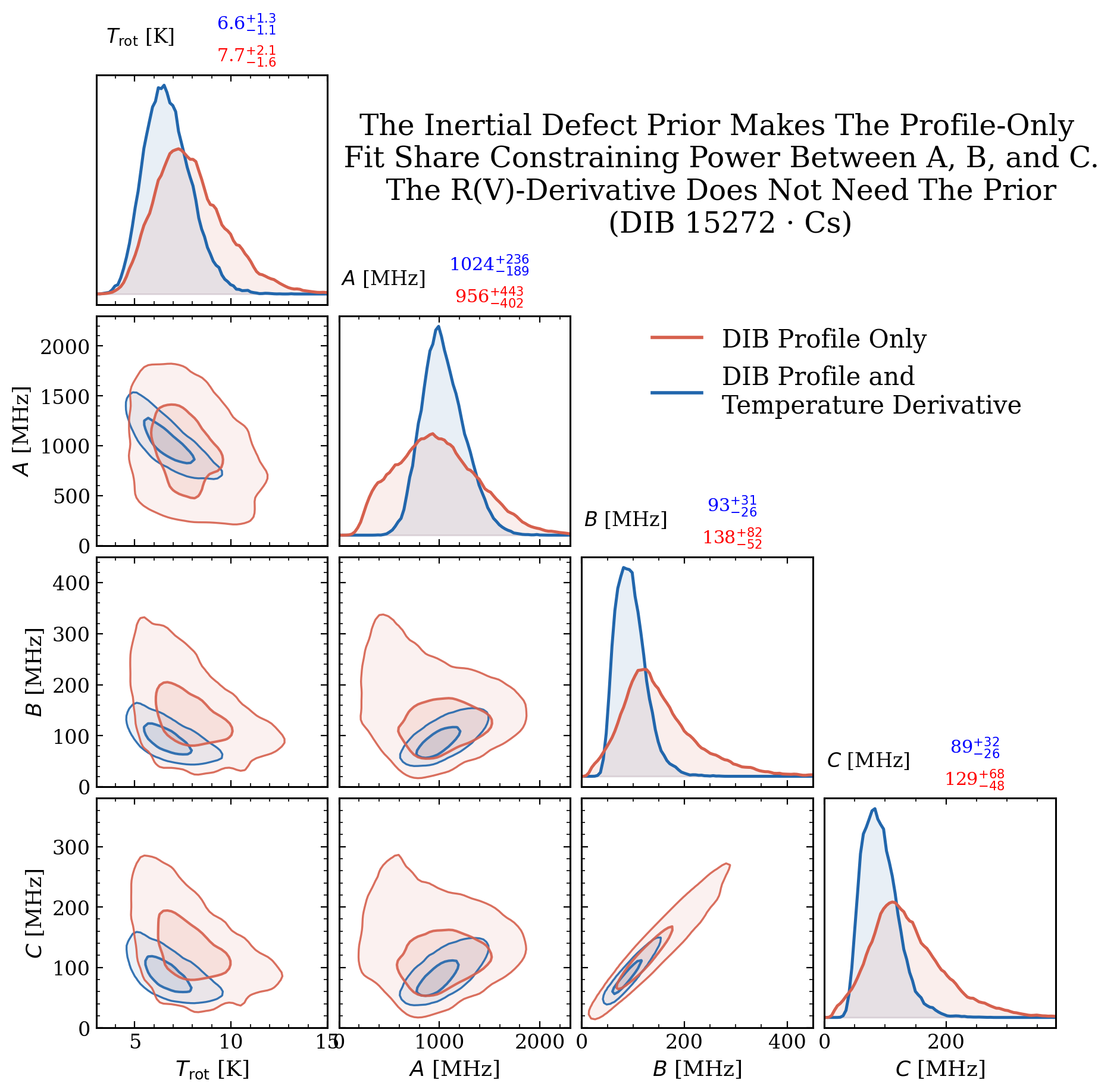}
    \caption{Even without a prior on molecular geometry (the inertial defect), our data can tightly constrain the three-dimensional geometry of each molecule --- here we show the \apDIBa. Imposing a prior on the inertial defect (right) is extremely constraining when fitting only the direct DIB profile, where it allows some of the constraining power from the principal rotational constant, C, be transferred to the other constants. Without this prior (left), a profile-only fit cannot constrain the three-dimensional geometry of a  DIB carrier.}
    \label{fig:corner_both_before_after}
\end{figure*}

We have here chosen to impose a prior on the inertial defect of the molecule, thereby linking the three rotational constants, A, B, C, together. Since this could be argued to presume the answer that we are claiming --- that we constrain the 3D structure of our DIB carriers --- we here show the impact of either imposing this prior or not. Plots, with and without the prior, for fitting either both the DIB profile and $R(V)$-derivative or just the DIB profile, can be seen in Figure \ref{fig:corner_both_before_after}. 

The inertial defect prior minorly impacts the joint fit, narrowing only the posterior width by taming the tails of the posterior without significantly shifting the central values (at most by 0.4 $\sigma$, a negligible change). This is not the case for fitting only the profile. As can be seen in the left side of Figure \ref{fig:corner_both_before_after}, without the inertial defect prior, the profile itself can only constrain a single rotational constant, with the others being completely unconstrained. With the inertial defect prior, the constraining power in the single rotational constant that can be constrained, $C$, is shared with the other rotational constants. When we also forward model the $R(V)$ derivative, the $T_{\rm{rot}}$ posterior for the \apDIBa tightens and shifts from $12.3^{+7.6}_{-3.9}$~K to $5.6^{+2.5}_{-1.5}$~K for the prior-free case. The degeneracy between A and B is broken, and they resolve into distinct values where $A \gg B$ and with $\sim35\%$ uncertainties. We observe that in many of the panels of the corner plot, our fiducial posterior overlaps a peak (or a ``mode'') within the broader posterior when only forward modeling the DIB profile.

\section{Changes in posterior center and width with different modeling choices}
\label{appsec:bias_width_modeling_choices}

\begin{figure*}
    \centering                               
    \includegraphics[width=0.8\linewidth, trim={0cm 0cm 0cm 1cm}, clip]{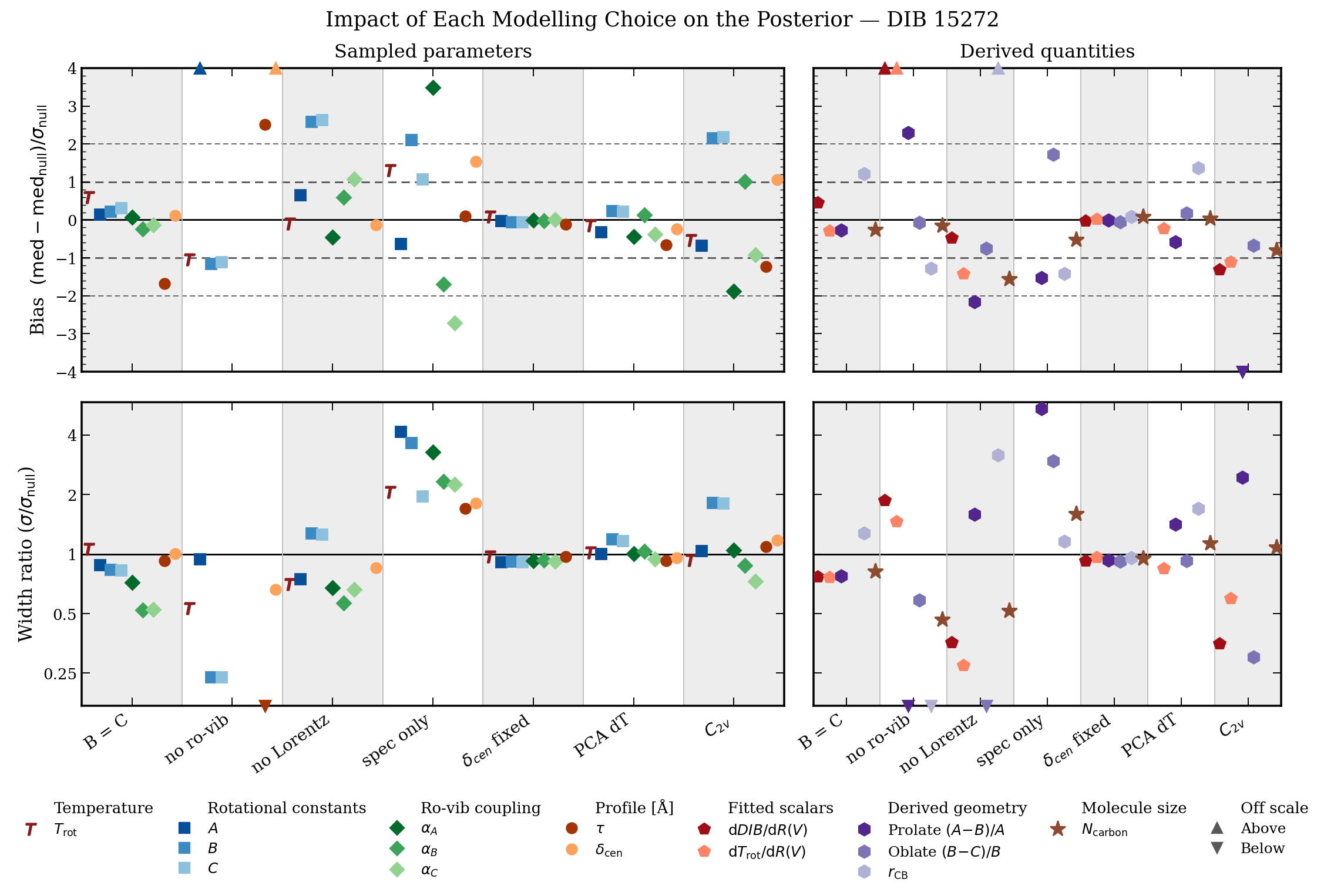}
    \includegraphics[width=0.8\linewidth, trim={0cm 0cm 0cm 1cm}, clip]{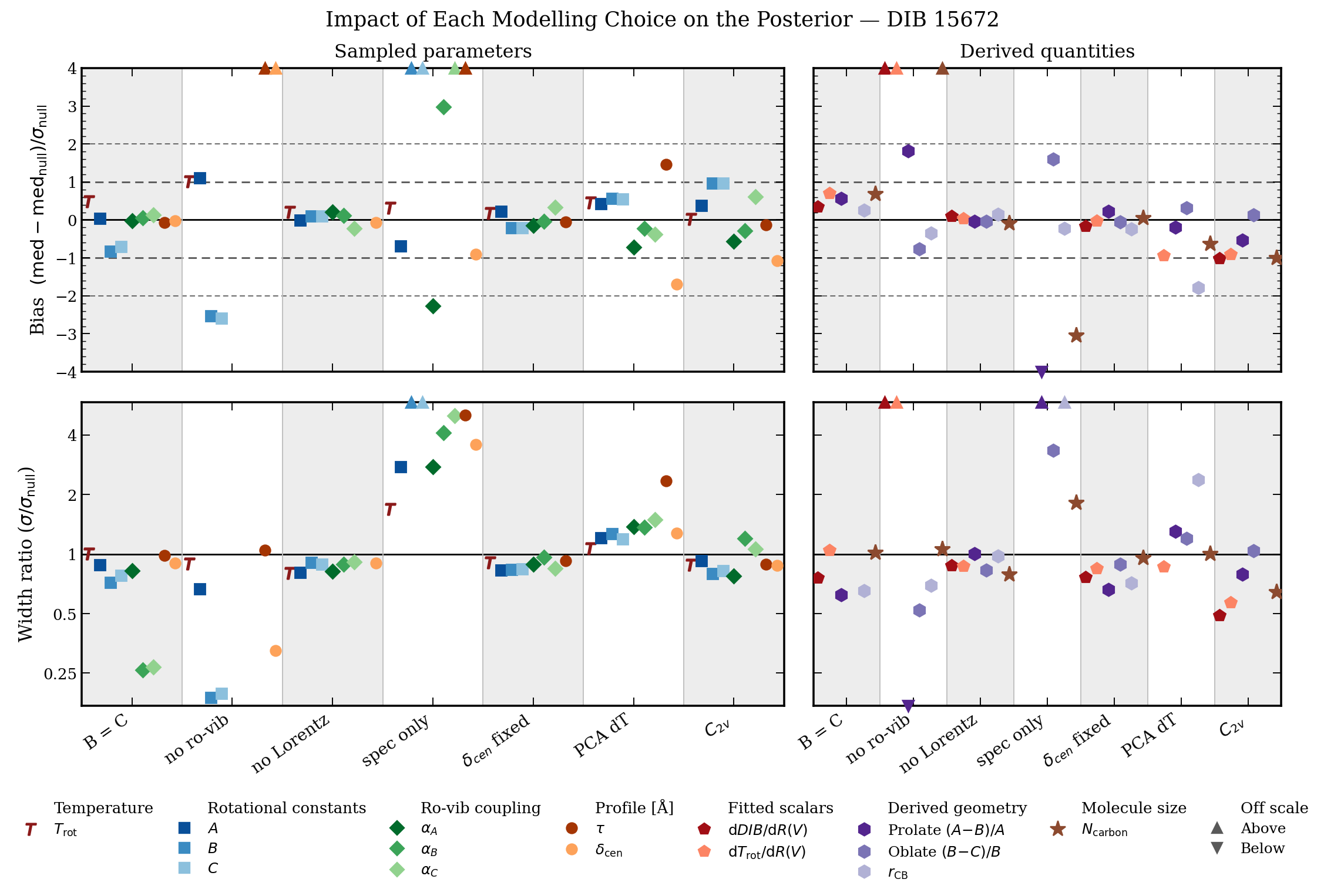}
    \caption{Biases and posterior widths for the \apDIBvala (upper panels) and \apDIBb (lower panels) with different modeling choices. The upper row shows changes in posterior central value when going from the fiducial setup presented in the main text to a slightly simpler model. The lower row shows the changes in posterior width with each simplification. Each simplification is a single change from the fiducial model. Changes that go beyond the limits of each axis are marked with a triangle.}
    \label{fig:bias_both}
\end{figure*}

A crucial question for any inference framework is the extent to which our results are being driven by our modeling choices, both in terms of the central values and posterior widths. In Figures \ref{fig:bias_both}, we show the changes in the central value of the posterior, as well as the posterior width resulting from a range of modeling choices that one could have reasonably made for both \apDIBa and \apDIBb. Each is a single change from the fiducial setup. These are:

\begin{itemize}
    \item \textbf{Assuming that $B=C$}: since both molecules are inferred to have $B\approx C$, one could set these equal to one another. This gives minor biases, but underestimates the uncertainties of almost all parameters.
    \item \textbf{No ro-vibrational coupling}: these couplings allow for asymmetry in the profile, and disallowing them has catastrophic impact on the posterior, making the posterior both biased and overconfident --- the telltale sign of deep model misspecification \citep[as discussed in][]{Jespersen2026_opticalIR}. Inference without ro-vibrational couplings is thus highly inappropriate.
    \item \textbf{No Lorentz broadening}: means that the profile must be broadened from some other combination of parameters, which biases the inferred rotational constants significantly, although only for \apDIBa, the only of the two DIBs to have a strong preference for a non-zero Lorentz broadening component. However, the posterior widths are systematically underestimated for both DIBs, but less so for the \apDIBb. 
    \item \textbf{Fitting only the spectrum}: without the temperature derivative gives very little constraining power across all parameters as evidenced by the much larger posterior widths. What is more concerning is that the central values scatter above and below the fiducial central values by $\pm2\sigma$ for the \apDIBa and $>\pm 4\sigma$ for the \apDIBb.
    \item \textbf{Keeping the central wavelength fixed}: at the median central wavelength of the fiducial posterior has a negligible impact on the central values of the inferred values, but makes the posterior widths underestimated by 5-10\% across all parameters. 
    \item \textbf{Postprocessing the $R(V)$-derivative with a Principal Component decomposition}: mainly destroys information, with little impact on the central values of our parameter, but a consistent widening of the posterior, reflecting that we have manually projected out information in the $R(V)$-derivative/thermal variation profile.
    \item \textbf{Assuming $C_{2v}$ instead of $C_s$ symmetry}: lightly biases the inferred parameters, especially for \apDIBa, which is the DIB which most strongly prefers a $C_s$ solution over $C_{2v}$.
 \end{itemize}

\section{AIC and BIC for comparing $C_s$ and $C_{2v}$}
\label{appsec:AIC_BIC}

Although model comparison, and particularly whether a higher-dimensional model is worth the additional parameters, can be done purely through comparisons of $\chi^2$ for the models discussed here, a few slightly more principled metrics can be computed to further confirm the conclusions drawn in the main text. These are the Akaike Information Criterion (AIC), its small-sample corrected version (AICc), and the Bayesian Information Criterion.

These are defined as follows. Throughout, $k$ denotes the number of free parameters, $n$ the number of data points, and $\hat{\mathcal{L}}$ the maximum likelihood of the model.

\begin{itemize}
\item The Akaike Information Criterion \citep[AIC,][]{Akaike1974_new_look} estimates the information the model loses when it approximates the true data-generating process, $\mathrm{AIC} = 2k - 2\ln\hat{\mathcal{L}}$. The second term rewards the quality of the fit, the first charges two units per parameter.
\item The corrected Akaike Criterion \citep[AICc,][]{Hurvich1989_regression_time} adds a finite-sample term, $\mathrm{AICc} = \mathrm{AIC} + 2k(k+1)/(n-k-1)$. The term grows as $k$ approaches $n$ and vanishes for $n \gg k$, where AICc and AIC agree. In our case ($n\approx80$ and $k\approx15$) it makes a small but mostly unimportant difference.
\item The Bayesian Information Criterion \citep[BIC,][]{Schwarz1978_dimension_model}, $\mathrm{BIC} = k\ln n - 2\ln\hat{\mathcal{L}}$, charges $\ln n$ per parameter. The penalty outgrows the AIC penalty once $n \gtrsim 8$. The difference between two models approximates the Bayes factor $B$ through $\Delta\mathrm{BIC} \approx -2\ln B$.
\end{itemize}
To translate $|\Delta|$ into the strength of evidence, we apply the scale of \citet{Kass1995_bayes_factors}. They define it for $2\ln B$, which $\Delta\mathrm{BIC}$ approximates, and the same thresholds serve as a rule of thumb for $\Delta\mathrm{AIC}$ and $\Delta\mathrm{AICc}$. \citet{Burnham2004_multimodel_inference} give a comparable scale for the AIC.

\begin{itemize}
\item $|\Delta| < 2$ marks no meaningful evidence for either model.
\item $2 \le |\Delta| < 6$ marks weak evidence (``positive'' in the original wording).
\item $6 \le |\Delta| < 10$ marks strong evidence.
\item $|\Delta| \ge 10$ marks very strong evidence.
\end{itemize}
The sign decides the direction. For example, if $\Delta = \text{model} - \text{reference}$, a negative value favors the model and a positive value favors the reference.

We show these values computed for the $C_s$ and $C_{2v}$ models in Tables \ref{tab:ic_all}, taking respectively the median $\chi^2$ and the maximum likelihood $\chi^2$ as our starting point. Regardless of which is taken, the story remains quite clear. There is very strong evidence for the \apDIBa that $C_s$ is preferred to $C_{2v}$, whereas there is no clear preference for \apDIBb.

We can furthermore take yet another approach through Wilk's theorem \citep{Wilks1938}, which can give us a Gaussian $\sigma$ for the two models being equivalently powerful for describing the data. Taking either the median posterior or maximum likelihood as starting point, we get a preference of $5.2-3.3 \sigma$ for the \apDIBa to be $C_s$ rather than $C_{2v}$, and $2.3-1.3\sigma$ for the \apDIBb. Once again, we are back to the same spot: the \apDIBa needs $C_s$, the \apDIBb is largely indifferent with our current data.

Comparing linear symmetry ($C_{\infty v}$) and $C_s$/$C_{2v}$, we observe a similar picture. The high statistical power in the \apDIBa enables us to firmly rule out the linear model, whereas the \apDIBb could potentially be argued to prefer the linear symmetry given the reduction of parameters used. This motivates further observations to unambiguously distinguish the molecular symmetry of the \apDIBb carrier.

\begin{table*}[p]
    \centering
    \caption{Information criteria for the $C_s$, $C_{2v}$, and linear ($C_{\infty v}$) models. The left block is built from the posterior-median $\chi^2_{\mathrm{total}}$ (Tables~\ref{tab:results_Cs} and~\ref{tab:results_C2v}, and Figure~\ref{fig:linear_both}). These criteria are formally defined at the maximum likelihood, so the left block is only approximate, but it compares directly with the main text. The right block is built from the maximum-likelihood $\chi^2_{\mathrm{total}}$. Both the direct profile and the $\mathrm{d}T$ profile enter $\chi^2$, so $N = 2N_{\mathrm{pix}}$. $k$ counts the nine (five in the case of linear symmetry) sampled molecular parameters plus the analytically profiled coefficients. $C_s$ carries one extra degree of freedom relative to $C_{2v}$, namely $\mu_b/\mu_a$. Each difference is the simpler model minus the more complex one, so a \emph{positive} value favors the more complex model.}
    \label{tab:ic_all}
    \hspace*{-40pt}
    \begin{tabular}{l@{\hspace{18pt}}cc@{\hspace{30pt}}cc}
        \hline\hline
        & \multicolumn{2}{c}{Posterior median $\chi^2$} & \multicolumn{2}{c}{Maximum likelihood $\chi^2$} \\
        & \apDIBvala & \apDIBvalb & \apDIBvala & \apDIBvalb \\
        \hline
        $N$                                     & 110 & 82 & 110 & 82 \\
        $k$ ($C_s$ / $C_{2v}$ / linear)         & 15 / 14 / 10 & 15 / 14 / 10 & 15 / 14 / 10 & 15 / 14 / 10 \\
        [4pt]
        \hline
        \multicolumn{5}{c}{\textbf{$C_s$}} \\[2pt]
        $\chi^2_{\mathrm{total}}$ & 40.8  & 14.5 & 9.8  & 7.7  \\
        $\mathrm{AIC}$            & 70.8  & 44.5 & 39.9 & 37.7 \\
        $\mathrm{AICc}$           & 75.9  & 51.8 & 45.0 & 45.0 \\
        $\mathrm{BIC}$            & 111.3 & 80.6 & 80.4 & 73.8 \\
        [4pt]
        \hline
        \multicolumn{5}{c}{\textbf{$C_{2v}$}} \\[2pt]
        $\chi^2_{\mathrm{total}}$ & 67.6  & 15.7 & 20.6 & 13.0 \\
        $\mathrm{AIC}$            & 95.6  & 43.7 & 48.6 & 41.0 \\
        $\mathrm{AICc}$           & 100.0 & 50.0 & 53.0 & 47.3 \\
        $\mathrm{BIC}$            & 133.4 & 77.4 & 86.4 & 74.7 \\
        [4pt]
        \hline
        \multicolumn{5}{c}{\textbf{$C_{\infty v}$ (linear)}} \\[2pt]
        $\chi^2_{\mathrm{total}}$ & 138.1 & 32.4 & 125.2 & 27.4 \\
        $\mathrm{AIC}$            & 158.1 & 52.4 & 145.2 & 47.4 \\
        $\mathrm{AICc}$           & 160.3 & 55.5 & 147.5 & 50.5 \\
        $\mathrm{BIC}$            & 185.1 & 76.5 & 172.3 & 71.5 \\
        [4pt]
        \hline
        \multicolumn{5}{c}{\textbf{Preference: $C_{2v} - C_s$} \;(positive favors $C_s$)} \\[2pt]
        $\Delta\chi^2$          & $+26.8$ & $+1.2$  & $+10.7$ & $+5.3$ \\
        $\Delta\mathrm{AIC}$    & $+24.8$ & $-0.8$  & $+8.7$  & $+3.3$ \\
        $\Delta\mathrm{AICc}$   & $+24.1$ & $-1.8$  & $+8.1$  & $+2.3$ \\
        $\Delta\mathrm{BIC}$    & $+22.1$ & $-3.2$  & $+6.0$  & $+0.9$ \\
        [4pt]
        \hline
        \multicolumn{5}{c}{\textbf{Preference: linear $- C_s$} \;(positive favors $C_s$)} \\[2pt]
        $\Delta\chi^2$          & $+97.3$ & $+17.9$ & $+115.4$ & $+19.7$ \\
        $\Delta\mathrm{AIC}$    & $+87.3$ & $+7.9$  & $+105.4$ & $+9.7$  \\
        $\Delta\mathrm{AICc}$   & $+84.4$ & $+3.7$  & $+102.5$ & $+5.5$  \\
        $\Delta\mathrm{BIC}$    & $+73.8$ & $-4.1$  & $+91.9$  & $-2.3$  \\
        [4pt]
        \hline
        \multicolumn{5}{c}{\textbf{Preference: linear $- C_{2v}$} \;(positive favors $C_{2v}$)} \\[2pt]
        $\Delta\chi^2$          & $+70.5$ & $+16.7$ & $+104.6$ & $+14.4$ \\
        $\Delta\mathrm{AIC}$    & $+62.5$ & $+8.7$  & $+96.6$  & $+6.4$  \\
        $\Delta\mathrm{AICc}$   & $+60.3$ & $+5.5$  & $+94.4$  & $+3.2$  \\
        $\Delta\mathrm{BIC}$    & $+51.7$ & $-0.9$  & $+85.8$  & $-3.3$  \\
        [6pt]
        \hline
    \end{tabular}
\end{table*}

\end{document}